\pdfoutput=1
\def\FULLPAPER{}
\documentclass[10pt,journal,compsoc]{IEEEtran}

\newif\iffullpaper
\ifdefined\FULLPAPER \fullpapertrue \else \fullpaperfalse \fi

\usepackage[T1]{fontenc}
\usepackage[utf8]{inputenc}
\usepackage{microtype}
\usepackage{amsmath,amssymb,bm,mathtools}
\usepackage{graphicx}
\usepackage{booktabs,multirow,tabularx,array,makecell}
\usepackage{xcolor}
\usepackage{tikz}
\usetikzlibrary{positioning,arrows.meta,fit,backgrounds,calc,shapes.geometric}
\usepackage{algorithm}
\usepackage[noend]{algpseudocode}
\usepackage{flafter}
\usepackage{fancyvrb}
\usepackage[most]{tcolorbox}
\usepackage{enumitem}
\usepackage{xurl}
\usepackage[nocompress]{cite}  
\usepackage{xr-hyper}    
\usepackage{hyperref}
\hypersetup{hidelinks}
\usepackage[nameinlink,capitalise]{cleveref}
\makeatletter\def\theHALG@line{\thealgorithm.\arabic{ALG@line}}\makeatother  

\setlist{itemsep=1pt,topsep=3pt}
\AddToHook{env/algorithmic/begin}{\small}  
\makeatletter  
\def\paragraph{\@startsection{paragraph}{4}{\parindent}{-0ex plus -0.1ex minus -0.1ex}{0ex}{\normalfont\normalsize\bfseries}}
\makeatother

\newcommand{\vS}{\textsf{S}}
\newcommand{\vD}{\textsf{D}}
\newcommand{\vN}{\textsf{N}}
\newcommand{\vSD}{\textsf{SD}}
\newcommand{\vSDN}{\textsf{SDN}}
\newcommand{\xv}[2]{\textsf{#1}$\to$\textsf{#2}}   
\newcommand{\Lsdn}{$\mathcal{L}_{\text{SDN}}$}

\definecolor{cS}{HTML}{0072B2}
\definecolor{cD}{HTML}{E69F00}
\definecolor{cN}{HTML}{009E73}
\definecolor{cH}{HTML}{CC79A7}
\definecolor{cG}{HTML}{666666}
\definecolor{best}{HTML}{E8F1FA}
\definecolor{hlterm}{HTML}{C0392B}

\providecommand{\suppblock}[1]{}
\usepackage{placeins}

\iffullpaper\else\fi

\begin{document}

\title{Windows Malware Analysis with Incomplete Evidence: Classifier Transfer Across Binaries, Sandbox Reports and Network Captures}

\author{ElMouatez~Billah~Karbab%
\IEEEcompsocitemizethanks{\IEEEcompsocthanksitem E.\,B.~Karbab is with the Joaan Bin Jassim Academy for Defence Studies, Al-Khor, Qatar.\protect\\
E-mail: mouatez@karbab.net. ORCID: 0000-0003-1293-8314.}}

\markboth{IEEE Transactions on Dependable and Secure Computing}%
{Karbab: Windows Malware Analysis with Incomplete Evidence}

\IEEEtitleabstractindextext{%
\begin{abstract}
Malware evidence comes in three parts: the binary file, the behaviour report of a sandbox, and the network traffic (pcap) that the sandbox records. Most detectors use only one of these views, and benign samples are mostly available as binaries only. We map the three views into one shared embedding space, so that a model trained on one view works on the other views. One encoder maps each view, written as text, to a vector. The training puts the three views of a sample close together, puts samples of the same family close together across views, and keeps benign binaries in a region apart from malware. We compare four encoder families: dense, learned sparse, fixed sparse with generalized canonical correlation analysis, and a dense--sparse hybrid. We evaluate on 29,654 samples of 40 families with all three views and on 223,793 files with the binary only. A detector trained only on binaries flags 99.6\% of malware behaviour reports. A family classifier trained on binaries labels behaviour reports with a micro-F1 of 0.920 with the hybrid encoder; the dense encoder gives 0.894 after our training and 0.035 before it. Many sandbox pcaps hold only background traffic; a coverage rule finds them and uses the other views instead. For binaries, a separate static detector raises the F1 to 0.990 at a 1\% false-positive threshold. The space also flags unseen families with an AUROC of 0.974. The code, data and models are public and fully reproduce the results: \url{https://github.com/Mouatez/windows-malware-incomplete-evidence}.
\end{abstract}

}

\maketitle
\IEEEdisplaynontitleabstractindextext
\IEEEpeerreviewmaketitle

\IEEEraisesectionheading{\section{Introduction}\label{sec:intro}}

\IEEEPARstart{M}{alware} analysis works on evidence, and the evidence of one sample comes in several forms. A mail gateway or an endpoint agent keeps the Windows Portable Executable (PE) file. A sandbox runs the file and writes a behaviour report with processes, file and registry operations, and mutexes. A network sensor records the traffic of the infected host in a packet capture (pcap). We call these three forms the \emph{static} view (\vS), the \emph{dynamic} view (\vD) and the \emph{network} view (\vN) of a sample.

The three views tell the same story in different languages. A ransomware binary holds the strings of its ransom note and the domains of its payment pages; its behaviour report shows the mass file renames that follow; its pcap shows the requests to the same remote hosts. Yet most learned detectors and family classifiers read one view only. Static models learn from the bytes or the parsed header of the PE file~\cite{anderson2018ember,raff2017malware}, dynamic models learn from API calls or reports~\cite{rieck2011automatic,kolosnjaji2016deep,karbab2019maldy}, and network models learn from flows or HTTP requests~\cite{perdisci2010behavioral}. Most multi-view systems fuse the views into one input and need all of them at inference time~\cite{mohaisen2015amal,han2019maldae,karbab2023swiftr,guo2026malcaff}; recent aligned models accept one view at inference, but they cover two views and no network traffic~\cite{zhang2025mpdroid}.

This design leaves three gaps in practice. \textbf{First}, the views of an incident are often incomplete. A security operations center may hold only a pcap from a network sensor, while the labelled training data of its family classifier are binaries. A model of one view cannot read another view, so the labels of one view do not help the analysis of the other. \textbf{Second}, benign software exists in large numbers only as binaries. Sandbox reports and pcaps of benign programs are rare, so a behaviour or traffic detector has malware examples but no benign examples. \textbf{Third}, the network view of a sandbox run is noisy. Many samples make no traffic of their own in a short run; their pcap holds only the background traffic of the guest system, such as updates and name resolution. A classifier that reads such a pcap learns the sandbox, not the sample.

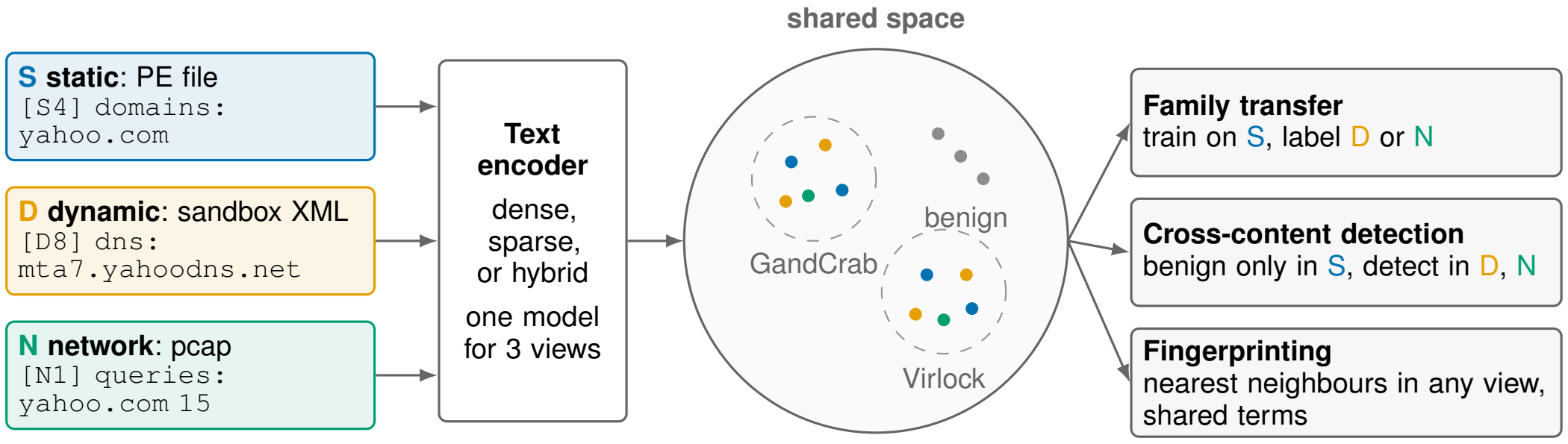
\begin{figure*}[!tbp]
\centering
\begin{tikzpicture}[
  font=\sffamily\scriptsize,
  view/.style={draw=#1, fill=#1!10, rounded corners=2pt, text width=3.05cm, minimum height=0.95cm, align=left, inner sep=3pt, line width=0.6pt},
  box/.style={draw=cG, fill=white, rounded corners=2pt, align=center, inner sep=3pt, line width=0.6pt},
  task/.style={draw=cG, fill=black!3, rounded corners=2pt, align=left, text width=3.6cm, minimum height=0.95cm, inner sep=3pt, line width=0.6pt},
  arr/.style={-{Latex[length=1.6mm]}, line width=0.6pt, draw=cG},
]
\node[view=cS] (S) {\textbf{\textcolor{cS}{S} static}: PE file\\[-1pt]\texttt{[S4] domains:}\\[-1pt]\texttt{yahoo.com}};
\node[view=cD, below=0.22cm of S] (D) {\textbf{\textcolor{cD}{D} dynamic}: sandbox XML\\[-1pt]\texttt{[D8] dns:}\\[-1pt]\texttt{mta7.yahoodns.net}};
\node[view=cN, below=0.22cm of D] (N) {\textbf{\textcolor{cN}{N} network}: pcap\\[-1pt]\texttt{[N1] queries:}\\[-1pt]\texttt{yahoo.com 15}};
\node[box, right=0.55cm of D, minimum height=3.2cm, text width=1.45cm] (E) {\textbf{Text}\\\textbf{encoder}\\[3pt]dense,\\sparse,\\or hybrid\\[3pt]one model\\for 3 views};
\draw[arr] (S.east) -- (E.west |- S.east);
\draw[arr] (D.east) -- (E.west |- D.east);
\draw[arr] (N.east) -- (E.west |- N.east);
\begin{scope}[shift={($(E.east)+(2.2cm,0)$)}]
  \draw[cG, line width=0.6pt, fill=black!2] (0,0) circle (1.7cm);
  \node[font=\sffamily\scriptsize\bfseries, text=cG] at (0,1.95) {shared space};
  \draw[dashed, cG!70] (-0.55,0.55) circle (0.55cm);
  \fill[cS] (-0.75,0.70) circle (1.6pt); \fill[cD] (-0.45,0.85) circle (1.6pt); \fill[cN] (-0.60,0.40) circle (1.6pt);
  \fill[cS] (-0.30,0.45) circle (1.6pt); \fill[cD] (-0.80,0.35) circle (1.6pt);
  \node[text=cG] at (-0.55,-0.2) {GandCrab};
  \draw[dashed, cG!70] (0.6,-0.45) circle (0.55cm);
  \fill[cS] (0.45,-0.30) circle (1.6pt); \fill[cD] (0.80,-0.30) circle (1.6pt); \fill[cN] (0.60,-0.70) circle (1.6pt);
  \fill[cD] (0.35,-0.65) circle (1.6pt); \fill[cS] (0.85,-0.60) circle (1.6pt);
  \node[text=cG] at (0.6,-1.22) {Virlock};
  \fill[black!45] (0.75,0.75) circle (1.6pt); \fill[black!45] (0.95,0.55) circle (1.6pt); \fill[black!45] (0.55,0.95) circle (1.6pt);
  \node[text=cG, anchor=north] at (0.8,0.42) {benign};
  \coordinate (spaceE) at (1.7,0);
\end{scope}
\draw[arr] (E.east) -- ++(0.5cm,0);
\node[task, right=0.55cm of spaceE, yshift=1.05cm] (T1) {\textbf{Family transfer}\\train on \textcolor{cS}{S}, label \textcolor{cD}{D} or \textcolor{cN}{N}};
\node[task, below=0.18cm of T1] (T2) {\textbf{Cross-content detection}\\benign only in \textcolor{cS}{S}, detect in \textcolor{cD}{D}, \textcolor{cN}{N}};
\node[task, below=0.18cm of T2] (T3) {\textbf{Fingerprinting}\\nearest neighbours in any view, shared terms};
\draw[arr] (spaceE) -- (T1.west);
\draw[arr] (spaceE) -- (T2.west);
\draw[arr] (spaceE) -- (T3.west);
\end{tikzpicture}
\caption{The idea of the paper. The static, dynamic and network views of a Windows sample are serialized as text and embedded in one space. A classifier fitted on the vectors of one view (here, static family labels and static-only benign files) is applied to the vectors of the other views.}
\label{fig:concept}
\end{figure*}

We address these gaps with one idea: \emph{map the three views of a sample into one vector space, so that a model trained on one view can be applied to any view}. \Cref{fig:concept} shows the idea. We serialize each view as structured text. One encoder reads the three texts and gives three vectors. The training pulls the three vectors of one sample together and pulls the vectors of one family into one region, in all views at the same time. After the training, a family classifier fitted on static vectors labels behaviour reports and pcaps, and a malware detector fitted on static vectors, with static-only benign files, flags malware behaviour reports. The same space supports nearest-neighbour fingerprinting: a pcap finds the binaries and reports of its family, and shared terms explain the match.

The idea builds on contrastive learning across modalities, which aligns images and text~\cite{radford2021learning} or several sensors~\cite{girdhar2023imagebind} in one space. Malware views differ from these modalities in three ways that shape our method. The views are long, structured and partly random, so the text serialization and the token budget matter. Benign samples have one view only, so the objective must use single-view data. The network view often holds no content that is specific to the sample, so the system must know when to trust it. We also do not assume that a large dense model is the best encoder for this text. Malware text is rich in exact tokens, such as domains, paths and mutex names, where lexical models are strong~\cite{robertson2009probabilistic,formal2021splade}. We therefore compare four encoder families as peers, on the same splits and with the same metrics. To our knowledge, this is the first work that aligns the static, dynamic and network views of malware in one space and tests classifiers across them.

\paragraph{Research questions} The study answers five questions.
\begin{itemize}[leftmargin=3.2em]
\item[\textbf{RQ1}] Which encoder family (dense, learned sparse, fixed sparse or hybrid) gives the best shared space, and which features of each view carry the cross-view signal?
\item[\textbf{RQ2}] How well does the space match the views of one sample when a query in one view searches the other views, in the six directions \xv{S}{D}, \xv{D}{S}, \xv{S}{N}, \xv{N}{S}, \xv{D}{N} and \xv{N}{D}?
\item[\textbf{RQ3}] Do families form clusters across views, and can the space attribute unseen samples and unseen families?
\item[\textbf{RQ4}] Can a detector trained on static vectors with static-only benign files detect malware in the dynamic and network views, and how well do family classifiers transfer across views?
\item[\textbf{RQ5}] Does the space stay useful under a time split, for packed samples, and when a view is missing or holds only sandbox noise?
\end{itemize}

\paragraph{Contributions} The paper makes the following contributions.
\begin{enumerate}[leftmargin=1.8em]
\item \textbf{A cross-view formulation of Windows malware analysis.} We define three views and two tasks across them: \emph{cross-view transfer}, where a classifier trained on one view (or view combination) is tested on another, and \emph{cross-content detection}, where a detector trained on static data with static-only benign files is tested on dynamic and network data. We give a $5\times5$ transfer protocol over the three views and two view combinations and a view-identity probe that tells true detection from a view shortcut (\cref{sec:problem}).
\item \textbf{A training objective for incomplete views.} The objective adds to the pairwise contrastive loss a cross-view supervised contrastive term and a benign prototype margin. The margin lets static-only benign files shape a space that the dynamic and network views also use (\cref{sec:method}).
\item \textbf{A peer comparison of four encoder families.} We train a dense text-embedding model with low-rank adapters (LoRA)~\cite{hu2022lora} and a learned sparse model with the same objective, align fixed sparse models with generalized canonical correlation analysis (GCCA), and fuse dense and sparse vectors. The hybrid gives the best transfer; the fixed sparse model is the best single system for static detection and instance retrieval (\cref{sec:rq1}).
\item \textbf{A noise-aware network view.} Background rules learned from training pcaps and a coverage flag find the 65\% of sandbox pcaps that hold only noise. The system labels the covered pcaps (micro-F1 0.882) and abstains on the others or falls back to the behaviour report, which raises the micro-F1 of a classifier on pcaps from 0.510 to 0.902 (\cref{sec:rq5}).
\item \textbf{A deployable two-head system and a large evaluation.} A private static detector, a separate model next to the shared space, reaches an F1 of 0.990 at a 1\% false-positive threshold, while the shared space serves the other views and the families. The evaluation covers 29,654 three-view samples of 40 families, 223,793 static-only files, unseen families, a time split, packed samples, missing views and case studies (\cref{sec:results,sec:cases}).
\item \textbf{Open data, models and code.} We release the full hash lists with family, label and split of all samples, the parsed views of the three-view data set, the model weights and the outputs of every run, with a reproduction guide that rebuilds every table from the released outputs (\cref{sec:repro}).
\end{enumerate}

The rest of the paper is organized as follows. \Cref{sec:related} reviews related work. \Cref{sec:problem} defines the problem and the threat model. \Cref{sec:method} presents the method, and \cref{sec:setup} the experimental setup. \Cref{sec:results} answers the research questions. \Cref{sec:cases} shows the system on case studies. \Cref{sec:discussion} discusses the results and future directions, and \cref{sec:conclusion} concludes.

\section{Background and related work}\label{sec:related}

This section reviews single-view malware analysis, multi-view analysis, contrastive and correlation methods for shared spaces, sparse text retrieval, and malware fingerprinting under drift. \Cref{tab:related} positions our work against the closest multi-view systems.
\begin{table*}[!tbp]
\centering
\caption{Comparison with the closest multi-view malware works. Views: static (\vS), dynamic (\vD), network (\vN). Shared space: one embedding space for all views. Transfer: a classifier trained on one view is tested on another. Single-view benign: benign samples with one view only. Encoders: comparison of dense and sparse encoder families.}
\label{tab:related}
\footnotesize
\begin{tabular}{@{}l l c c c c c@{}}
\toprule
Work & Platform & Views & Shared space & Transfer & \makecell{Single-view\\benign} & Encoders \\
\midrule
AMAL~\cite{mohaisen2015amal} & Windows & \vD, \vN & -- & -- & -- & -- \\
MalDAE~\cite{han2019maldae} & Windows & \vS, \vD & -- & -- & -- & -- \\
SwiftR~\cite{karbab2023swiftr} & Win./Android & \vS, \vD & -- & -- & -- & -- \\
Celik et al.~\cite{celik2018detection} & several & \vS, \vD & -- & \vD$\to$\vS{} (priv.\ inf.) & -- & -- \\
Ngo et al.~\cite{ngo2023fast} & Windows & \vS, \vD & -- & \vD$\to$\vS{} (distil.) & -- & -- \\
MPDroid~\cite{zhang2025mpdroid} & Android & \vS, \vD & \checkmark & \makecell{one view at\\inference} & -- & -- \\
MalCAFF~\cite{guo2026malcaff} & Windows & \vS, \vD & \checkmark & -- & -- & -- \\
\textbf{This work} & Windows & \vS, \vD, \vN & \checkmark & \checkmark{} (25 cells) & \checkmark & \checkmark{} (4 families) \\
\bottomrule
\end{tabular}
\end{table*}

\subsection{Single-view malware analysis}

\paragraph{Static view} Machine learning on the PE file is the most common form of Windows malware detection~\cite{ucci2019survey}. EMBER~\cite{anderson2018ember} defined a benchmark of parsed header, section, import and string features with a gradient-boosted model; BODMAS~\cite{yang2021bodmas} and SOREL-20M~\cite{harang2020sorel} added larger and more recent sets with family labels and time stamps. End-to-end models read the raw bytes~\cite{raff2017malware} or fuse several groups of static features~\cite{kolosnjaji2017empowering}. Static models are fast and need no execution, but packing and obfuscation hide most of the content~\cite{ugartepedrero2015sok}. Packing is also a source of bias: a detector may learn the packer instead of the malware~\cite{aghakhani2020malware,gibert2025assessing}. Our feature groups keep the packer marks, and we test packed samples separately. Graph and code representations, such as assembly similarity for authorship~\cite{alrabaee2019bineye} and retrieval of similar functions~\cite{karbab2026asmrag}, give finer static views; they are compatible with our design as further text views.

\paragraph{Dynamic view} Sandboxes such as CWSandbox~\cite{willems2007toward} record the actions of a running sample. Rieck et al.\ classified and clustered these reports with string features~\cite{rieck2008learning,rieck2011automatic}, and Bayer et al.\ clustered behaviour profiles at scale~\cite{bayer2009scalable}. Later work learned from system-call and API sequences with neural networks~\cite{kolosnjaji2016deep,karbab2018maldozer}. A line of work treats the report as natural-language text: MalDy~\cite{karbab2019maldy} applied text models to behaviour reports from several sandboxes, MalBERT~\cite{rahali2021malbert} fine-tuned a language model, and BD-MDLC~\cite{babu2024bdmdlc} encoded long behaviour descriptions with a long-input transformer. Our serialization follows this line and extends it to all three views. Ransomware has received specific dynamic detectors based on file-system activity~\cite{kharraz2016unveil,continella2016shieldfs,scaife2016cryptolock}; our case studies show that such file traces also link the dynamic view to the static strings.

\paragraph{Network view} Network-based detection finds infected hosts by their traffic. BotHunter~\cite{gu2007bothunter} and BotMiner~\cite{gu2008botminer} correlate dialogue and flow patterns, Perdisci et al.\ cluster malware by the structure of its HTTP requests~\cite{perdisci2010behavioral}, and Anderson and McGrew detect malware in encrypted traffic with TLS features~\cite{anderson2017machine}. Client fingerprints such as JA3~\cite{althouse2017ja3} and pre-trained traffic transformers such as ET-BERT~\cite{lin2022etbert} treat traffic as a sequence of tokens, which supports our text serialization of pcaps. Sandbox traffic has known pitfalls: short runs, dead servers and background traffic of the guest system~\cite{rossow2011sandnet,rossow2012prudent}. We measure this effect and build a coverage rule for it.

\subsection{Multi-view malware analysis}

Several systems combine views. AMAL~\cite{mohaisen2015amal} builds one feature vector from the file, registry and network artefacts of a sandbox run. MalDAE~\cite{han2019maldae} correlates and fuses static and dynamic API sequences. SwiftR~\cite{karbab2023swiftr} fingerprints ransomware across platforms with hybrid static and dynamic features, and RecMaL~\cite{yang2023recmal} uses hybrid analysis to correct family labels. These systems fuse the views into one input, so they need all views at inference and cannot label a view that was not present in training. Two recent works align views in a learned space. MalCAFF~\cite{guo2026malcaff} pre-trains a static and a dynamic encoder with a contrastive loss and fuses them by cross-attention for Windows detection; it still needs both views at inference. MPDroid~\cite{zhang2025mpdroid} aligns static and dynamic call graphs of Android apps and allows a detector on one modality. Li et al.~\cite{li2025multimodal} align two static modalities of Android apps. None of these works includes the network view, tests cross-view transfer of classifiers, or handles benign samples that have one view only.

Static-only benign data relate to \emph{learning with privileged information}: features that exist only at training time, such as sandbox output, can improve a run-time detector~\cite{celik2018detection}. Ngo et al.~\cite{ngo2023fast} distil a static and dynamic teacher into a static student. These methods move knowledge in one direction, from the dynamic to the static view. Our shared space moves it in all directions, and the benign prototype margin uses static-only benign files to shape the space for the other views.

\subsection{Shared spaces: contrastive learning and correlation analysis}

Contrastive learning trains an encoder to give close vectors for related inputs and distant vectors for unrelated ones. InfoNCE~\cite{oord2018representation} and its use in SimCLR~\cite{chen2020simple} made this the standard self-supervised objective; SupCon~\cite{khosla2020supervised} adds labels so that all samples of one class become positives. CLIP~\cite{radford2021learning} applied a symmetric InfoNCE loss to image--text pairs and showed that a classifier defined in one modality works in the other. ImageBind~\cite{girdhar2023imagebind} bound six modalities to one space through pairs with images. Two effects of such spaces matter here. The \emph{modality gap}~\cite{liang2022mind} offsets the vectors of each modality, which we remove by view centering. Missing modalities at test time can harm fused models~\cite{ma2022multimodal}, which we address with view combinations and the coverage rule. Prototype and margin losses~\cite{snell2017prototypical,wang2018cosface} inspired our benign prototype term.

Text-embedding models trained for retrieval~\cite{reimers2019sentence}, such as the Qwen3 Embedding series~\cite{zhang2025qwen3}, read long structured text and can be adapted cheaply with low-rank adapters (LoRA)~\cite{hu2022lora}. Before deep learning, correlation analysis was the classic tool for a shared space: canonical correlation analysis (CCA)~\cite{hotelling1936relations} finds maximally correlated projections of two views, generalized CCA~\cite{kettenring1971canonical,carroll1968generalization} extends it to more views, and deep CCA~\cite{andrew2013deep} learns non-linear projections. We use GCCA to give the fixed sparse encoders a shared space, which makes them true peers of the trained encoders.

\subsection{Sparse retrieval and explanation}

Lexical models weight the terms of a text. Term frequency--inverse document frequency (TF-IDF)~\cite{salton1988term} and BM25~\cite{robertson2009probabilistic} remain strong baselines in retrieval, because exact terms carry much of the meaning of a query. The sparse lexical and expansion model (SPLADE)~\cite{formal2021splade,formal2021spladev2,lassance2024spladev3} learns sparse term weights with a pre-trained language model, adds expansion terms, and keeps the vectors sparse with the FLOPS regularizer~\cite{paria2020minimizing}. Dense and sparse scores are often fused, for example by reciprocal rank fusion~\cite{cormack2009reciprocal}. Malware text is full of exact identifiers, such as domains, paths and mutex names, so lexical models are natural candidates; sparse vectors also explain a match by its shared terms. Our study compares dense, learned sparse and fixed sparse encoders on the same cross-view malware tasks, which shows where exact terms are enough and where a trained dense space adds value.

\subsection{Fingerprinting, open set and drift}

Malware fingerprinting groups samples by family to support triage and attribution. Cypider~\cite{karbab2016cypider} and its successor~\cite{karbab2020scalable} built similarity networks of Android apps and found families as communities, and graph analysis gives fast unsupervised fingerprints~\cite{karbab2025graph}. Recent work adds language models to detection with retrieval and uncertainty estimates~\cite{karbab2026asmrag,karbab2026quantifiable}. Family labels from antivirus engines are noisy and need normalization~\cite{sebastian2016avclass}; we align the names of our two sets and report open-set results. Open-set recognition rejects inputs from unknown classes~\cite{scheirer2013toward,bendale2016towards}, and CADE~\cite{yang2021cade} detects drifting samples with a contrastive space. Concept drift is a central problem of malware classifiers~\cite{jordaney2017transcend,barbero2022transcending,karbab2021petadroid}: random splits overstate the accuracy, and TESSERACT~\cite{pendlebury2019tesseract} and Arp et al.~\cite{arp2022dos} call for time-aware and leakage-free evaluation. BenchMFC~\cite{jiang2024benchmfc} studies family classification under drift. Our evaluation follows these rules: group-based splits against near-duplicate leakage, a time split, unseen families, and an open-set class.

\section{Problem statement and threat model}\label{sec:problem}

\paragraph{Views} A sample $x$ has up to three views: the static view $x^{\vS}$ (the PE file), the dynamic view $x^{\vD}$ (the sandbox report) and the network view $x^{\vN}$ (the pcap of the sandbox run). A \emph{three-view} sample has all of them. A \emph{static-only} sample has only $x^{\vS}$; all benign files in this study are static-only. A family label $y \in \mathcal{Y}$ is known for the three-view malware, and a detection label (malware or benign) is known for all samples.

\paragraph{Shared space} A serializer $\rho_v$ turns view $v$ into text, and an encoder $f$ maps the text to a unit vector $\mathbf{z}^v = f(\rho_v(x^v)) \in \mathbb{R}^{d}$. The same encoder serves the three views; a view prefix tells it which view it reads. We also use two \emph{view combinations}: $\mathbf{z}^{\vSD}$ is the mean of the normalized \vS{} and \vD{} vectors, and $\mathbf{z}^{\vSDN}$ the mean of all three. The five \emph{inputs} are thus $\mathcal{V} = \{\vS, \vD, \vN, \vSD, \vSDN\}$.

\paragraph{Task 1: cross-view transfer} For a pair $(u, v) \in \mathcal{V}^2$, a family classifier $h$ is fitted on the vectors $\mathbf{z}^u$ of the training samples and tested on the vectors $\mathbf{z}^v$ of the test samples. We write the cell as \xv{u}{v}. The diagonal cells (\xv{S}{S}, \xv{D}{D}, \dots) are the usual single-view tasks. The off-diagonal cells measure transfer: \xv{S}{N}, for example, labels pcaps with a classifier that saw only binaries. The 25 cells form the transfer matrix. Its mean micro-F1 (equal to the accuracy, \cref{sec:metrics}) is our main summary of a space.

\paragraph{Task 2: cross-content detection} A malware detector $g$ is fitted on static vectors only: malware binaries and benign binaries. Its threshold is set to a 1\% false-positive rate (FPR) on the benign validation binaries. We test it in two protocols. In \textbf{P1}, $g$ scores the static test vectors (F1, area under the ROC curve (AUC)) and the dynamic and network vectors of test malware (recall at the static threshold). In \textbf{P2}, $g$ scores a mixed set of malware \vD{} (or \vN) vectors and benign \vS{} vectors. P2 has a shortcut: a detector could separate the two classes by their view, not by their content. A \emph{view-identity probe} controls this. The probe is a logistic regression trained to tell static from dynamic (or network) vectors of training malware. If the probe reaches an AUC near 0.5 on the mixed set, the views are not linearly separable, and a high P2 AUC is unlikely to come from a linear view cue. P1 and P2 measure the malware side only: benign reports and pcaps do not exist in our data, so the false-positive rate on these views is not measured (\cref{sec:discussion}).

\paragraph{Task 3: fingerprinting} Given one view of a query sample, the space returns the nearest vectors of a gallery in any view. Instance retrieval asks for the other views of the same sample; family retrieval asks for a sample of the same family. Open-set attribution asks whether the query belongs to a known family at all.

\paragraph{Threat model and scope} The defender owns the sandbox and the sensors and trusts their output. The attacker controls the sample and may pack it, delay its activity, or avoid the network. The attacker does not control the training data and does not craft inputs against the encoder; adaptive attacks on the embedding are a direction for future work (\cref{sec:discussion}). We analyse existing reports and pcaps only; no sample is executed in this study.

\section{Method}\label{sec:method}

\begin{figure*}[!tbp]
\centering
\begin{tikzpicture}[
  font=\sffamily\scriptsize,
  inp/.style={draw=#1, fill=#1!10, rounded corners=2pt, minimum width=2.3cm, minimum height=0.55cm, align=center, inner sep=2pt, line width=0.6pt},
  box/.style={draw=cG, fill=white, rounded corners=2pt, align=center, inner sep=3pt, line width=0.6pt},
  arr/.style={-{Latex[length=1.5mm]}, line width=0.6pt, draw=cG},
  lab/.style={font=\sffamily\scriptsize\bfseries, text=cG, anchor=west},
]
\node[lab] at (0,3.55) {(a) Training};
\node[inp=cS, anchor=west] (s) at (0,2.85) {PE file (\textcolor{cS}{\textbf{S}})};
\node[inp=cD, anchor=west] (d) at (0,2.15) {report (\textcolor{cD}{\textbf{D}})};
\node[inp=cN, anchor=west] (n) at (0,1.45) {pcap (\textcolor{cN}{\textbf{N}})};
\node[inp=black, anchor=west] (b) at (0,0.75) {benign PE (S only)\,};
\node[box, minimum height=2.75cm, text width=1.9cm] (ser) at (3.95,1.8) {extract,\\normalize,\\filter noise,\\serialize as\\key--value text};
\foreach \x in {s,d,n,b} \draw[arr] (\x.east) -- (ser.west |- \x.east);
\node[box, minimum height=2.75cm, text width=2.3cm] (enc) at (6.75,1.8) {\textbf{shared encoder} $f$\\[3pt]Qwen3-Embedding\\+ LoRA,\\or SPLADE\\[3pt]view prefix};
\draw[arr] (ser) -- (enc);
\node[draw=cH, fill=cH!10, rounded corners=2pt, align=left, inner sep=4pt, line width=0.6pt, text width=5.15cm, minimum height=2.75cm] (L) at (11.72,1.8)
 {\textbf{\Lsdn{} objective}\\[3pt]
  $\mathcal{L}_{\text{pair}}$: InfoNCE on S--D, S--N, D--N\\[2pt]
  $+\,\lambda_x\mathcal{L}_{\text{xsc}}$: positives = same family in any view\\[2pt]
  $+\,\lambda_b\mathcal{L}_{\text{proto}}$: malware and benign prototypes with a margin (all views)};
\draw[arr] (enc.east) -- node[above, font=\sffamily\scriptsize, text=cG]{vectors} (L.west);
\draw[arr, dashed, draw=cH] ([yshift=-0.75cm]L.west) -- node[below, font=\sffamily\scriptsize, text=cH!75!black, align=center]{gradient} ([yshift=-0.75cm]enc.east);
\node[box, anchor=north west, fill=black!3, text width=7.2cm, align=left] (G) at (0,0.15) {\textbf{Fixed sparse peers} (no gradient): TF-IDF, BM25 or Stage-2\\$\to$ SVD per view $\to$ GCCA (training split)};
\draw[cG!60, line width=0.4pt] (0,-1.15) -- (0,-1.15 -| L.east);
\node[lab] at (0,-1.45) {(b) Inference};
\node[inp=cG, anchor=west, text width=1.9cm, minimum height=1.25cm] (q) at (0,-2.4) {new sample:\\any of S, D, N};
\node[box, text width=1.9cm, minimum height=1.25cm] (e2) at (3.95,-2.4) {embed and\\center per view};
\node[box, text width=1.65cm, minimum height=1.25cm] (cov) at (6.35,-2.4) {N coverage\\rule (Alg.~\ref{alg:nabstain})};
\node[box, text width=2.05cm, minimum height=1.25cm] (hyb) at (8.95,-2.4) {hybrid vector\\$[\mathbf{z}_{\text{dense}}\,\Vert\,\mathbf{z}_{\text{Stage-2}}]$};
\node[box, anchor=east, text width=3.7cm, align=left, fill=black!3, minimum height=1.25cm] (out) at (L.east |- 0,-2.4) {$\bullet$ detection: private S head,\\\hspace*{0.6em}shared head for D and N\\$\bullet$ family or \emph{other}\\$\bullet$ neighbours and shared terms};
\draw[arr] (q) -- (e2); \draw[arr] (e2) -- (cov); \draw[arr] (cov) -- (hyb); \draw[arr] (hyb) -- (out);
\end{tikzpicture}
\caption{Training and inference. (a) The three views of a malware sample and the static view of benign files pass through the serializer and one shared encoder. The \Lsdn{} objective (\cref{sec:loss}) combines a pair loss on the three view pairs, a cross-view supervised contrastive (SupCon) loss on families, and a benign prototype margin. (b) At inference, one or more views of a new sample are embedded; the coverage rule removes noise-only pcaps; light heads give the family, the detection score and the nearest neighbours.}
\label{fig:arch}
\end{figure*}
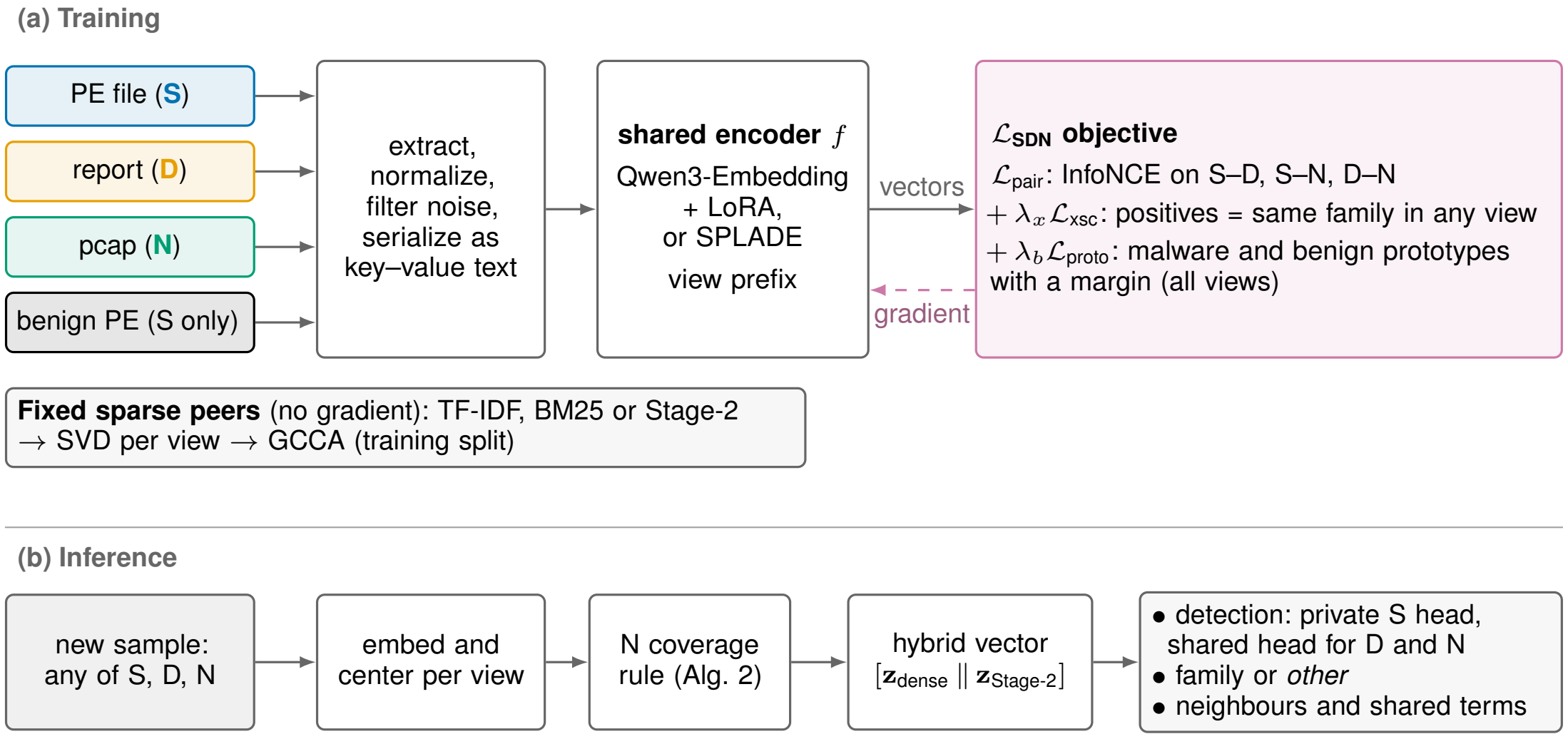

\Cref{fig:arch} gives an overview of the method. Three extractors parse the PE file, the sandbox report and the pcap into feature groups (\cref{sec:serial}). A serializer writes each view as key--value text within a token budget. An encoder maps the texts into the shared space; we study four encoder families (\cref{sec:dense,sec:sparse,sec:gcca,sec:hybrid}). Light classifiers on the shared vectors give the family, the detection score and the nearest neighbours. Two rules complete the system: a coverage rule for noise-only pcaps (\cref{sec:nnoise}) and a private static detector (\cref{sec:twohead}).

\subsection{View extraction and serialization}\label{sec:serial}

\begin{table*}[!tbp]
\centering
\caption{Feature groups of the three views. The selected groups (bold) come from a one-group-at-a-time search on validation data. The noise filter removes items that occur in more than a fraction $p$ of the training samples and in at least 3 families.}
\label{tab:groups}
\footnotesize
\begin{tabularx}{\textwidth}{@{}l l >{\raggedright\arraybackslash}X l@{}}
\toprule
View & Group & Content & Noise filter \\
\midrule
\multirow{4}{*}{\textcolor{cS}{\textbf{S}} static} & \textbf{S1, S2} & PE header fields; section names, sizes, entropy and flags & none \\
 & \textbf{S4} & strings: URLs, domains, IPs, registry paths, ransom words & \\
 & \textbf{S5, S6} & resources and languages; packer and anomaly flags & \\
 & S3, S7 & imports; entry-point code (not selected) & \\
\midrule
\multirow{4}{*}{\textcolor{cD}{\textbf{D}} dynamic} & \textbf{D2} & operation counts per section and per operation type & $p=0.05$ \\
 & \textbf{D4} & file operations with normalized paths & \\
 & \textbf{D6, D8} & mutexes, services, COM objects, injection; network events of the report & \\
 & D1, D3, D5, D7 & processes; operation sequence; registry; modules (not selected) & \\
\midrule
\multirow{3}{*}{\textcolor{cN}{\textbf{N}} network} & \textbf{N1, N2} & DNS queries and answers; destination address, port and protocol & $p=0.2$ \\
 & \textbf{N3--N7} & protocol mix; HTTP requests; TLS versions and server name indication (SNI); flows; timing & \\
 & \textbf{N8} & character 3-grams of the queried DNS names & \\
\bottomrule
\end{tabularx}
\end{table*}

\paragraph{Feature groups} The extractors read the views as offline data. The static extractor parses the PE header, the section table, the resources and the printable strings. The dynamic extractor parses the XML report of the sandbox (process tree, operation log, objects and network events). The network extractor parses the pcap into DNS, destination, protocol, HTTP, TLS, flow and timing records. Each extractor gives named \emph{feature groups} (\cref{tab:groups}). A group is the unit of our feature search: we added or removed one group at a time and kept the change only if the validation scores improved. \Cref{sec:rq1} gives the scores and the results. The selected set has five static, four dynamic and eight network groups. Imports (S3), entry-point code (S7), the operation sequence (D3) and loaded modules (D7) gave no gain and are left out.

\paragraph{Normalization and noise} Malware text holds many random tokens, such as random file names and GUIDs, which differ in every run. The normalizer replaces them with the tokens \texttt{<RND>} and \texttt{<GUID>}, and the sample's own file name with \texttt{<SELF>}. In this way, two runs of one family give the same text. The sandbox itself adds items to every report and pcap, such as system library loads and the update traffic of the guest. A frequency filter, fitted on the training samples only, removes the items that occur in a large fraction of samples across several families (\cref{tab:groups}).

\begin{figure*}[!tbp]
\centering
\input{figures/sample_views}
\caption{Serialized text of the three views of one GandCrab sample (test part; some lines shortened). Coloured terms occur in two or three views. The shared domain \texttt{yahoo} links the static strings, the DNS events of the report and the DNS queries of the pcap.}
\label{fig:sample}
\end{figure*}

\paragraph{Serialization} Each view becomes key--value text with one line per field, under a group header such as \texttt{[S4]}. \Cref{fig:sample} shows the three texts of one GandCrab sample. Long views do not fit the input of an encoder, so a \emph{fair-share} budget gives each group an equal share of the token budget and passes the unused share to the next group. The budgets are 512 tokens for \vS{} and \vD{} and 256 tokens for \vN. These budgets fit the 512-token input of the learned sparse encoder (\cref{sec:sparse}), so that all encoder families read the same text.

\subsection{Dense encoder}\label{sec:dense}

The dense encoder is the text-embedding model Qwen3-Embedding-0.6B~\cite{zhang2025qwen3}, which has 0.6 billion parameters. An instruction prefix names the view (for example, ``Represent the sandbox behaviour report of a Win32 malware sample''), so that one model can read the three views. The vector is the mean of the last hidden states, normalized to unit length ($d=1024$). We train LoRA adapters~\cite{hu2022lora} of rank 16 on all linear layers and keep the base weights fixed. We chose these settings in a validation sweep on an earlier split with 621 validation samples (300 steps, one seed per change, MRR over the six directions). Rank 16 (0.183, seed standard deviation 0.004) beat rank 8 (0.174) and matched rank 32 (0.184). Adapters on all linear layers beat adapters on the attention layers only (0.169). A frozen encoder with trained linear heads lost 28\% of the MRR (0.131). The adapters keep the trained part small, so that one base model can serve several sets of adapters~\cite{hu2022lora}.

\subsection{Training objective}\label{sec:loss}

A training batch $\mathcal{B}$ holds three-view malware samples, static-only benign files and static-only unlabelled malware files. The objective, which we call \Lsdn, has three terms.

\paragraph{Pair loss} For a view pair $(u,v)$, the two views of one sample are a positive pair and the other samples of the batch are negatives. With cosine similarity $s(\cdot,\cdot)$ and temperature $\tau$, the loss of direction $u\to v$ is
\begin{equation}
\ell_{u\to v} = -\frac{1}{|\mathcal{B}_{uv}|}\sum_{i\in\mathcal{B}_{uv}} \log \frac{\exp\big(s(\mathbf{z}^u_i,\mathbf{z}^v_i)/\tau\big)}{\sum_{j\in\mathcal{B}_{uv}\cup\mathcal{E}_v}\exp\big(s(\mathbf{z}^u_i,\mathbf{z}^v_j)/\tau\big)},
\end{equation}
where $\mathcal{B}_{uv}$ holds the samples with both views and $\mathcal{E}_v$ holds extra negatives: for $v=\vS$, the static-only files of the batch. The pair loss is symmetric (InfoNCE~\cite{oord2018representation}, as in CLIP~\cite{radford2021learning}) and covers the three pairs:
\begin{equation}
\mathcal{L}_{\text{pair}} = \sum_{(u,v)\in\{(\vS,\vD),(\vS,\vN),(\vD,\vN)\}} \tfrac{1}{2}\big(\ell_{u\to v}+\ell_{v\to u}\big).
\end{equation}

\paragraph{Cross-view SupCon} The pair loss aligns the views of one sample, but it treats two samples of one family as negatives. The supervised contrastive loss~\cite{khosla2020supervised} adds family structure. We pool the vectors of all views in the batch; for an anchor $a$, the positives $P(a)$ are the vectors of the same family in \emph{any} view:
\begin{equation}
\mathcal{L}_{\text{xsc}} = \sum_{a} \frac{-1}{|P(a)|}\sum_{p\in P(a)} \log\frac{\exp(s(\mathbf{z}_a,\mathbf{z}_p)/\tau)}{\sum_{k\neq a}\exp(s(\mathbf{z}_a,\mathbf{z}_k)/\tau)}.
\end{equation}
This term asks the static vector of a Virlock sample to lie near the network vectors of other Virlock samples, which is the property that cross-view transfer needs.

\paragraph{Benign prototype margin} Benign files have one view, so they cannot enter the pair loss. Two learned prototypes, $\mathbf{c}_{\text{mal}}$ and $\mathbf{c}_{\text{ben}}$, give them a role. Every vector of the batch, in every view, is pulled to the prototype of its class with an additive margin $m$~\cite{wang2018cosface}:
\begin{equation}
\mathcal{L}_{\text{proto}} = -\frac{1}{|\mathcal{Z}|}\sum_{\mathbf{z}\in\mathcal{Z}} \log\frac{\exp\big((s(\mathbf{z},\mathbf{c}_{t})-m)/\tau_p\big)}{\splitfrac{\exp\big((s(\mathbf{z},\mathbf{c}_{t})-m)/\tau_p\big)}{{}+\exp\big(s(\mathbf{z},\mathbf{c}_{\bar t})/\tau_p\big)}},
\end{equation}
where $t$ is the class of $\mathbf{z}$ and $\bar t$ the other class. Because the dynamic and network vectors of malware are pulled to the same prototype as the static vectors of malware, the benign side of the space is defined by static files and stays away from malware behaviour and traffic. For the trained encoders, this term restores the malware--benign axis that the SupCon term weakens (\cref{sec:rq1}). The fixed sparse systems get a similar axis without it, because their static SVD sees the benign training files (\cref{sec:gcca}).

\paragraph{Full objective} The objective is
\begin{equation}
\mathcal{L}_{\text{SDN}} = \mathcal{L}_{\text{pair}} + \lambda_x\,\mathcal{L}_{\text{xsc}} + \lambda_b\,\mathcal{L}_{\text{proto}},
\end{equation}
with $\tau=0.05$, $\lambda_x=\lambda_b=0.5$, $m=0.2$ and $\tau_p=0.1$. In the validation sweep of the pair loss, a lower temperature (0.02), a learned temperature and larger batches (64 and 128 at the same number of seen samples) all gave a lower retrieval score than these settings, and $\lambda_x=1.0$ gave a lower transfer than $\lambda_x=0.5$. In the ladder of eight objectives (L0--L6 and L3b) that we compared on validation data (\cref{sec:rq1}), this objective is L4. \Cref{alg:train} gives the training step.

\begin{algorithm}[!tbp]
\caption{One training step of the \Lsdn{} objective.}\label{alg:train}
\small
\begin{algorithmic}[1]
\Require batch of three-view malware $\{(x^{\vS}_i,x^{\vD}_i,x^{\vN}_i,y_i)\}$, static-only benign $\{b_k\}$ and static-only malware $\{m_l\}$; encoder $f$ with adapters $\phi$; prototypes $\mathbf{c}_{\text{mal}},\mathbf{c}_{\text{ben}}$
\State $\mathbf{z}^v_i \gets f(\text{prefix}_v \,\Vert\, \rho_v(x^v_i))$ for $v\in\{\vS,\vD,\vN\}$ \Comment{one encoder, view prefix}
\State $\mathbf{e}_k \gets f(\text{prefix}_{\vS}\,\Vert\,\rho_{\vS}(b_k))$, \quad $\mathbf{e}'_l \gets f(\text{prefix}_{\vS}\,\Vert\,\rho_{\vS}(m_l))$
\State $\mathcal{L} \gets 0$
\For{$(u,v)\in\{(\vS,\vD),(\vS,\vN),(\vD,\vN)\}$}
  \State $\mathcal{L} \gets \mathcal{L} + \frac12(\ell_{u\to v}+\ell_{v\to u})$ \Comment{static-only rows are extra negatives}
\EndFor
\State $\mathcal{L} \gets \mathcal{L} + \lambda_x\,\textsc{SupCon}\big(\{\mathbf{z}^v_i\}_{i,v},\{y_i\}\big)$ \Comment{positives: same family, any view}
\State $\mathcal{L} \gets \mathcal{L} + \lambda_b\,\textsc{ProtoMargin}\big(\{\mathbf{z}^v_i\}\cup\{\mathbf{e}'_l\}\to\mathbf{c}_{\text{mal}},\ \{\mathbf{e}_k\}\to\mathbf{c}_{\text{ben}}\big)$
\State update $\phi$, $\mathbf{c}_{\text{mal}}$, $\mathbf{c}_{\text{ben}}$ with AdamW on $\nabla\mathcal{L}$
\end{algorithmic}
\end{algorithm}

\subsection{Learned sparse encoder}\label{sec:sparse}

SPLADE~\cite{formal2021splade} maps a text to a weight for every term of the BERT vocabulary, including expansion terms that are not in the text. Its vectors are sparse and each dimension is a word, so a match can be read as a list of shared terms. We fine-tune \texttt{naver/splade-v3}~\cite{lassance2024spladev3} with the same \Lsdn{} objective and add the FLOPS regularizer~\cite{paria2020minimizing} (weight $10^{-3}$), which keeps the vectors sparse. SPLADE reads at most 512 tokens, which fits the budgets of \cref{sec:serial}.

\subsection{Fixed sparse encoders and generalized CCA}\label{sec:gcca}

TF-IDF and BM25~\cite{salton1988term,robertson2009probabilistic} need no training, but they have no shared space: the static and the network text of one sample share few terms. We therefore learn a linear map from each view into a common space with generalized canonical correlation analysis (GCCA)~\cite{kettenring1971canonical,carroll1968generalization}. All statistics are fitted on the training split only.

We use three fixed sparse systems. \emph{TF-IDF char} and \emph{BM25 char} weight hashed character 3--5-grams of the serialized text. \emph{Stage-2} (named after the development stage that introduced it) is a richer pipeline: word 1--2-grams per feature group, at most 30{,}000 terms per group, sublinear TF-IDF and a unit norm per group. For each view $v$, a truncated singular value decomposition (SVD) reduces the matrix to $k$ dimensions ($\mathbf{F}_v\in\mathbb{R}^{n\times k}$, centered). The MAXVAR form of GCCA~\cite{kettenring1971canonical} then looks for a common representation $\mathbf{G}\in\mathbb{R}^{n\times d}$ that all views predict well:
\begin{equation}
\min_{\mathbf{G},\{\mathbf{W}_v\}} \sum_{v\in\{\vS,\vD,\vN\}} \big\|\mathbf{G}-\mathbf{F}_v\mathbf{W}_v\big\|_F^2 \quad\text{s.t.}\quad \mathbf{G}^\top\mathbf{G}=n\mathbf{I}.
\end{equation}
The solution takes $\mathbf{G}$ from the top-$d$ eigenvectors of $\sum_v \mathbf{F}_v(\mathbf{F}_v^\top\mathbf{F}_v+\lambda\mathbf{I})^{-1}\mathbf{F}_v^\top$, and $\mathbf{W}_v=(\mathbf{F}_v^\top\mathbf{F}_v+\lambda\mathbf{I})^{-1}\mathbf{F}_v^\top\mathbf{G}$. A new view vector is mapped by its SVD and $\mathbf{W}_v$. We use $k=512$, a ridge $\lambda$ of $0.1$ times the mean eigenvalue, and $d=256$ for Stage-2 and $d=128$ for the character models. On validation data, $d=256$ and $d=128$ gave the same transfer for Stage-2 (0.835 and 0.838 micro-F1), but $d=256$ gave the better static detection (F1 0.962 against 0.956). The static SVD also sees the benign training files, so that benign files are well represented; the GCCA itself needs paired rows and uses malware only.

\subsection{Hybrid encoder and view centering}\label{sec:hybrid}

The dense and the Stage-2 spaces make different errors: the dense model reads context and expansion, the Stage-2 model counts exact terms. The \emph{hybrid} vector is the concatenation of the two unit vectors, $[\mathbf{z}_{\text{dense}} \,\Vert\, \mathbf{z}_{\text{Stage-2}}]$. A concatenation lets a classifier weight the two parts and needs no fusion parameter. On validation data, the hybrid had the best mean transfer of all systems (0.859 micro-F1, against 0.842 for the dense and 0.835 for the Stage-2 system), so we chose it as the main system before the test.

Contrastive spaces show a \emph{modality gap}: the vectors of each modality lie in their own cone, offset from the others~\cite{liang2022mind}. A classifier trained on one view then sees a shifted input on another view. We remove the offset with \emph{view centering}: after the encoder, we subtract from each vector the mean training vector of its view, $\tilde{\mathbf{z}}^v=\mathbf{z}^v-\bm{\mu}_v$, where $\bm{\mu}_v$ is the mean over the malware training samples. We do not normalize the vectors again. Benign and static-only files use the static mean $\bm{\mu}_{\vS}$. Centering is cheap and has a large effect: without it, a probe identifies the view of a vector with an AUC of 1.00, and the P2 protocol is not valid. With it, the probe AUC drops to 0.50 (\cref{sec:rq4}).

\subsection{Noise-aware network view}\label{sec:nnoise}

A sandbox run lasts a few minutes. Many samples make no connection of their own in that time: they wait, they need a command, or their servers are gone. Their pcap then holds only the background traffic of the guest system. The frequency filter of \cref{sec:serial} removes frequent items, but it misses background items of medium frequency. We therefore add \emph{background rules} built from the most frequent network items of the training pcaps: the update services of the browser and of the operating system, the address ranges of these services, the local name services (NetBIOS, LLMNR, SSDP, DHCP), and the resolver and host name of the sandbox. The rules look at training data only.

After the rules, a pcap is \emph{covered} if at least one sample-specific item remains: a DNS name, an HTTP host, a TLS server name, a public destination, or an HTTP request. Otherwise it is \emph{noise-only}. A family label for a noise-only pcap is a guess, so the system abstains on the network view and falls back to the dynamic view (or from \vSDN{} to \vSD). \Cref{alg:nabstain} gives the rule. It needs no new model: it uses the predictions of the existing heads.

\begin{algorithm}[!tbp]
\caption{Network coverage, abstain and fallback.}\label{alg:nabstain}
\small
\begin{algorithmic}[1]
\Require pcap items $I$ of a sample; background rules $R$ (from training pcaps); heads $h_{u\to\vN}$, $h_{u\to\vD}$, $h_{u\to\vSDN}$, $h_{u\to\vSD}$
\State $I' \gets \{\,i\in I : i \text{ matches no rule in } R\,\}$
\State $\textit{covered} \gets \exists\, i\in I'$ that is a DNS name, HTTP host, TLS SNI, public destination or HTTP request
\If{target is \vN}
  \State \Return $h_{u\to\vN}(\mathbf{z}^{\vN})$ \textbf{if} \textit{covered} \textbf{else} $h_{u\to\vD}(\mathbf{z}^{\vD})$ \Comment{abstain on N, fall back to D}
\ElsIf{target is \vSDN}
  \State \Return $h_{u\to\vSDN}(\mathbf{z}^{\vSDN})$ \textbf{if} \textit{covered} \textbf{else} $h_{u\to\vSD}(\mathbf{z}^{\vSD})$
\EndIf
\end{algorithmic}
\end{algorithm}

\subsection{Classification and detection heads}\label{sec:twohead}

\paragraph{Heads} The shared vectors feed light classifiers: a multilayer perceptron (MLP) for families and for detection, and a logistic regression and LightGBM~\cite{ke2017lightgbm} as alternatives. We fixed the head on validation data; the MLP was the best on the transfer matrix. The heads train in seconds on a CPU.

\paragraph{Rare families and open set} A family with few training samples cannot be learned well, and a sample of a new family has no correct label. The rare-family rule maps the families with fewer than 10 training samples to one class \emph{other}. Eight of the 40 families are below this limit; together they hold 21 training samples (0.1\%), too few to learn a family region. A test sample is \emph{other} when the top class is such a family or when the top probability is below a threshold $\theta$. We choose $\theta$ on validation data only.

\paragraph{Two-head system} A shared space must serve three views, so its static vectors keep only what the views share. Detection on the static view, however, gains from static details that have no dynamic or network counterpart, such as numeric header fields. The two-head system adds a \emph{private} static detector next to the shared space: a LightGBM model on EMBER-style numeric features~\cite{anderson2018ember} and an SVD of the static word TF-IDF. The private head is a separate model that does not use the shared space. It decides on binaries; the shared space decides on behaviour reports and pcaps, and gives families and neighbours for all views. We remove the build-era fields (linker and operating-system versions, timestamp, DLL characteristics) from the numeric features, because they separate old benign software from newer malware without any malicious content. The text of the shared space keeps these fields. Two facts limit their effect there: the main detection test pairs malware and benign files from the same period (\cref{sec:data}), and in the feasibility study on a data subset, the removal of the era fields changed the detection AUC of the fixed sparse and frozen dense models by at most 0.012. \Cref{alg:infer} summarizes the inference.

\begin{algorithm}[!tbp]
\caption{Inference of the two-head system for a new sample with any subset of views (deployment form; \cref{sec:results} evaluates each view and head separately).}\label{alg:infer}
\small
\begin{algorithmic}[1]
\Require available views $A\subseteq\{\vS,\vD,\vN\}$; encoder $f$; view means $\bm{\mu}_v$; private detector $g_{\text{priv}}$; shared heads $g$, $h$; thresholds $t_{\text{priv}}$, $t$ (1\% FPR on validation benign files); open-set threshold $\theta$
\State $\mathbf{z}^v \gets \text{normalize}\big(f(\rho_v(x^v))\big) - \bm{\mu}_v$ for $v\in A$ \Comment{view centering}
\If{$\vN\in A$ and the pcap is not covered (\cref{alg:nabstain})} remove \vN{} from $A$ \EndIf
\State \textit{malicious} $\gets$ $\big[\vS\in A \wedge g_{\text{priv}}(x^{\vS})>t_{\text{priv}}\big] \vee \big[\exists v\in A\setminus\{\vS\}: g(\mathbf{z}^v)>t\big]$
\State $\mathbf{z} \gets$ mean of $\{\mathbf{z}^v\}_{v\in A}$ \Comment{\vS, \vD, \vN, \vSD{} or \vSDN}
\State $\mathbf{p} \gets h(\mathbf{z})$; \textit{family} $\gets \arg\max \mathbf{p}$ \textbf{if} $\max\mathbf{p}\ge\theta$ \textbf{else} \emph{other}
\State \textit{neighbours} $\gets$ $k$ nearest gallery vectors of $\mathbf{z}$ in every view; shared terms from a lexical (BM25) model of the same texts
\State \Return \textit{malicious}, \textit{family}, \textit{neighbours}
\end{algorithmic}
\end{algorithm}

\section{Experimental setup}\label{sec:setup}

\subsection{Data}\label{sec:data}

\begin{table*}[!tbp]
\centering
\caption{Data sets and splits. Three-view samples have the static (\vS), dynamic (\vD) and network (\vN) views; the other sets are static-only. The 40 families hold between 1 and 3,014 samples. The splits keep near-duplicate groups in one part.}
\label{tab:data}
\footnotesize
\begin{tabular}{@{}l l r r r r l@{}}
\toprule
Set & Views & Samples & Train & Val & Test & Group unit of the split \\
\midrule
Win32 malware + ransomware & \vS, \vD, \vN & 29,654 & 17,776 & 6,210 & 5,668 & static digest and family \\
Win32 benign & \vS & 24,120 & 14,472 & 4,824 & 4,824 & sample \\
PE~ML malware + benign & \vS & 199,673 & 119,802 & 39,936 & 39,935 & import hash \\
\quad of which malware & & 114,632 & & & & \\
\midrule
Time split (three-view) & \vS, \vD, \vN & 29,654 & 17,792 & 5,931 & 5,931 & sandbox analysis time \\
Leave-families-out & \vS, \vD, \vN & 29,654 & 14,335 & 4,829 & 4,786 & 6 families held out (5,704) \\
\bottomrule
\end{tabular}
\end{table*}

\Cref{tab:data} lists the data sets: the malware and ransomware sets (merged into one row), the Win32 benign set, and the PE~ML malware and benign sets; the last two rows give the scenario splits. The two three-view sets come from one sandbox: a Windows~7 SP1 (32-bit) guest that writes an XML behaviour report and a pcap for each run. The malware set holds 17 families and the ransomware set 25 families; the family labels come with the data sets. We merged the two sets after we aligned the two family names that differ only in spelling (Virlock and VirLock; Expiro and Xpiro), which gives $17+25-2=40$ families. No sample is in both sets. The union has 29,654 three-view samples of 40 families, analysed between December 2023 and July 2024.

Benign software has only the static view. The \emph{Win32 benign} set holds 24,120 PE files. With the malware and ransomware sets, it forms the \emph{Win32 sets}, named after their source; all files in all sets are Windows PE executables. The \emph{PE~ML} sets~\cite{lester2021pe} hold 114,632 malware and 85,041 benign executables from the same collection period (about 2018), after two label filters: we keep benign files with no antivirus detection and drop malware files with none. The PE~ML sets have no family labels. They give the main detection test, because their two classes come from the same period and cannot be told apart by their build era. We removed the samples whose MD5 or SHA-256 hash occurs in two sets, with one exception that a check of the released hash lists found: 53 benign files are in both benign sets, with the same label; 21 of them are in a training part of one set and in the test part of the other (0.1\% of the benign test files).

\subsection{Splits}\label{sec:splits}

We split by sample, never by view, so that the three views of a sample are always in the same part. Malware families contain many near-copies, and a random split would put copies of one build in the training and the test parts. We therefore group the three-view samples by a \emph{static digest} (a hash of the section table, the imports and the strings) within each family, and assign whole groups to the parts (60/20/20). The 29,654 samples form 19,065 groups; the largest group holds 883 Nemty samples. The PE~ML sets are grouped by import hash in the same way. Two scenario splits test robustness: a \emph{time split} by sandbox analysis time (the oldest 60\% for training) and a \emph{leave-families-out} split that holds out six families (Virtob, Muce, VJadtre, CryptoLocker, Nemty and Phobos; 5,704 samples) as unseen families.

\subsection{Protocol}\label{sec:protocol}

All choices use the validation part only: the feature groups, the objective, the checkpoint, the heads, the detection thresholds and the open-set threshold. The detection threshold is the 99th percentile of the detector scores of the benign validation files (1\% FPR). We then ran the test part once, with every setting frozen. Two disclosures apply. First, the coverage rule and the rare-family class came from the error analysis of an earlier development round on the same split; their settings (rules from training pcaps, threshold $\theta$) come from training and validation data only, and we also report the strict values, without these two rules. Second, the scenario metrics of the fixed sparse systems were recomputed once after a fix of their vector space, with no change of settings. The dense and hybrid systems were trained with three seeds; we report the mean, and each table states whether its brackets give the range over seeds or a 95\% bootstrap confidence interval (1,000 resamples). The fixed sparse systems are deterministic; SPLADE and the models of the scenario splits have one seed. Figures that show one seed of the dense or hybrid system use seed 2, the seed chosen on validation data, and say so in the caption. The detector of P1 and P2 is trained on the static vectors of the three-view training malware, the PE~ML training files and the Win32 benign training files.

\subsection{Metrics}\label{sec:metrics}

\textbf{Family classification:} micro-F1 (equal to the accuracy), macro-F1 over the 40 families, and macro-F1 over the families with at least 10 training samples (macro$_{\geq10}$), because eight families have fewer than 10 training samples. \textbf{Detection:} AUC, F1 and true-positive rate (TPR) at the 1\% FPR threshold, and the malware recall of the \vD{} and \vN{} vectors at that threshold. \textbf{Retrieval:} mean reciprocal rank (MRR) and recall at $k$ (R@$k$) of the other views of the same sample, in a gallery of all test samples, for the six directions (each ordered pair of two different views); and the family hit rate of the first neighbour. \textbf{Clusters:} normalized mutual information (NMI) and adjusted Rand index (ARI)~\cite{hubert1985comparing} of an average-linkage clustering of the \vSDN{} vectors. \textbf{Open set:} the area under the ROC curve (AUROC) of the top class probability, for known against \emph{other} samples.

\subsection{Baselines and controls}\label{sec:baselines}

The four encoder families are peers, not baselines: each gives a full system. We add four references. \emph{Zero-shot} Qwen3-Embedding and SPLADE use the pre-trained weights without our training; they show what the training adds. A \emph{pairwise} model trained on \vS--\vD{} only shows what the network view adds. An \emph{EMBER-style} LightGBM on static numeric features~\cite{anderson2018ember} is a strong single-view reference. A logistic regression with shuffled labels is a sanity control in every cell; in the development round it reached a micro-F1 of 0.041--0.043 and a detection AUC of 0.506, that is, chance level. The EMBER-style reference reaches a static family micro-F1 of 0.964 (macro$_{\geq10}$ 0.948), on par with the hybrid \xv{S}{S} cell (0.967); it cannot read the other views.

\subsection{Implementation}\label{sec:impl}

The dense encoder trains for 1,500 steps with batches of 32 three-view samples, 16 benign files and 16 PE~ML files; AdamW, a learning rate of $2\times10^{-4}$ with 5\% warm-up, and a weight decay of 0.01. We keep the checkpoint with the best validation transfer (checked every 300 steps). One run takes about 4.7 hours on one NVIDIA TITAN RTX. SPLADE uses the same objective with a learning rate of $10^{-4}$ and batches of 64. The fixed sparse systems and all heads run on CPUs. We used PyTorch 2.7, Transformers 4.51, PEFT 0.15, scikit-learn and LightGBM, with all tools pinned by Nix~\cite{dolstra2004nix}. Each run directory keeps its configuration, code version, seed, split, embeddings, scores and logs, so that every number in this paper can be computed again from the stored outputs.

\suppblock{sec-repro}

\section{Results}\label{sec:results}

This section answers the five research questions on the test part. Unless stated otherwise, the main system is the hybrid encoder with the MLP head, and values are the mean of three seeds.

\subsection{RQ1: Encoder families and training objective}\label{sec:rq1}

\begin{figure}[!tp]
\centering
\includegraphics[width=\columnwidth]{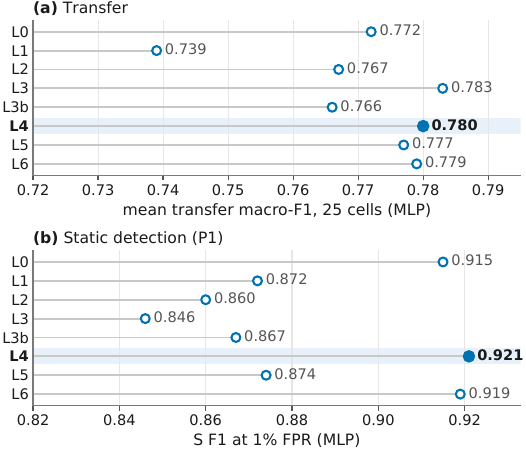}
\caption{Objective ladder on validation data (dense encoder, data subset, one seed). (a) Mean transfer macro-F1 of the 25 cells (MLP head). (b) Static detection F1 at the 1\% FPR threshold (P1). L4 (pair loss, cross-view SupCon and benign prototype margin, highlighted) stays within 0.01 of the best transfer and gives the best detection in this one-seed comparison.}
\label{fig:ladder}
\end{figure}

\paragraph{Objective} \Cref{fig:ladder} compares eight objectives on validation data with the dense encoder: the pair loss (L0), a cyclic pair schedule (L1), L0 with extra two-view subsets (L2), L0 with cross-view SupCon at weight 0.5 (L3) or 1.0 (L3b), L3 with the benign prototype margin (L4, our objective \Lsdn) or with a benign SupCon term (L5), and a volume-based multimodal loss with the L4 terms (L6). The pair loss alone (L0) already gives a usable space. Cross-view SupCon (L3) raises the transfer, but it lowers the detection of dynamic and network malware, because family clusters do not encode the malware--benign axis. The benign prototype margin (L4) restores this axis: the static F1 rises from 0.846 to 0.921, and the dynamic and network recall at the static threshold rises to 0.998 and 0.995, while the transfer stays within 0.01 of the best objective. With three seeds, L6 reached a higher detection F1 than L4 (0.908 against 0.882) but a larger spread of the transfer (0.008 against 0.003); we chose L4 for its stable transfer, the main target of the paper.

\begin{figure}[!tbp]
\centering
\includegraphics[width=\columnwidth]{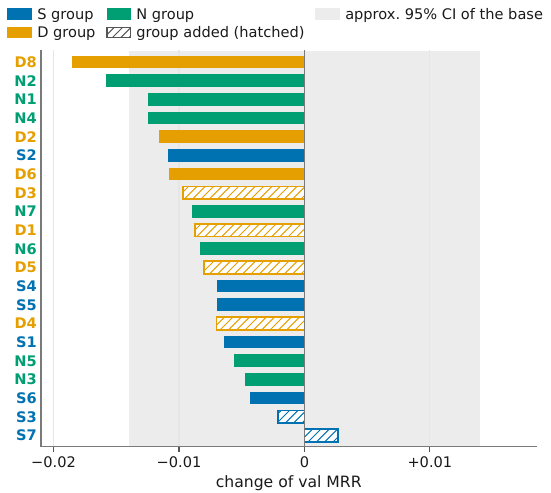}
\caption{Feature-group search on validation data (data subset; fixed sparse character model with CCA; base MRR 0.2225). Each bar is the change of the six-direction MRR when one group is removed (solid) or added (hatched). The grey band is the approximate 95\% confidence interval of the base value.}
\label{fig:featdrop}
\end{figure}

\paragraph{Features} \Cref{fig:featdrop} shows the one-group-at-a-time search on the validation part of a data subset (621 samples), with the six-direction MRR of a fixed sparse model as the score. Every removal of a selected group lowers the MRR, but only two changes leave the confidence band of the base value: D8 and N2. The largest losses come from the network events of the report (D8, $-0.019$), the destinations (N2) and the DNS and HTTP records of the pcap (N1, N4), and the operation counts (D2): the cross-view link rests on network identifiers that appear in more than one view. Adding imports (S3), the operation sequence (D3), registry operations (D5) or processes (D1) gives no gain; these groups are long and mostly specific to one view. A second search on the full validation part scored each change by the family F1 of a LightGBM model and by the transfer F1, and added the file operations (D4) and the DNS name grams (N8), each for a gain of about 0.01. The features matter less than the encoder and the objective: no single group changes the scores by more than 0.02.

\paragraph{Encoder families} \Cref{tab:encoders} compares the encoder families on the same splits, heads and thresholds. All trained systems give a useful shared space: their transfer micro-F1 lies between 0.806 and 0.851, and their static detection AUC between 0.992 and 0.999. Three findings stand out.

\begin{table*}[!tbp]
\centering
\caption{Encoder families on the test part. Transfer: mean of the 25 cells of the transfer matrix (MLP head). Detection: P1 with the threshold at 1\% FPR of the validation benign files. Retrieval: MRR over six directions; clusters: NMI of the \vSDN{} vectors. Hybrid and dense: mean of three seeds; SPLADE: one seed; fixed sparse: deterministic. The hybrid concatenates two spaces and is evaluated for classification only (--). Best value per column in bold.}
\label{tab:encoders}
\small
\begin{tabular}{@{}l l c c c c c c c c@{}}
\toprule
& & \multicolumn{2}{c}{Transfer} & \multicolumn{4}{c}{Detection (P1)} & & \\
\cmidrule(lr){3-4}\cmidrule(lr){5-8}
Family & System & Micro & Mac$_{\geq10}$ & AUC & F1 & \vD{} rec. & \vN{} rec. & MRR & NMI \\
\midrule
Hybrid & Dense ‖ Stage-2 & \textbf{.851} & \textbf{.800} & .998 & .954 & \textbf{.996} & \textbf{1.000} & -- & -- \\
Dense & Qwen3 + LoRA & .834 & .762 & .997 & .948 & \textbf{.996} & .999 & .066 & .824 \\
Learned sparse & SPLADE & .806 & .733 & .995 & .893 & .773 & .803 & .072 & .820 \\
Fixed sparse & Stage-2 GCCA & .829 & .779 & \textbf{.999} & \textbf{.974} & .978 & .962 & \textbf{.108} & \textbf{.832} \\
 & TF-IDF char & .806 & .740 & .992 & .921 & .947 & .929 & .074 & .795 \\
 & BM25 char & .807 & .745 & .994 & .924 & .915 & .878 & .073 & .814 \\
\bottomrule
\end{tabular}
\end{table*}

\emph{First}, the hybrid is the best system for cross-view transfer (0.851 micro, 0.800 macro$_{\geq10}$), ahead of each of its parts. The dense part and the Stage-2 part make different errors, and the head combines them. \emph{Second}, a well-built fixed sparse pipeline is a strong peer. Stage-2 with GCCA is the best single system for static detection (F1 0.974) and for instance retrieval (MRR 0.108), with no gradient training at all. Exact terms such as domains, mutexes and paths carry much of the signal in malware text. \emph{Third}, SPLADE is the weakest learned encoder. Its static detection is good (AUC 0.995), but its dynamic and network recall at the static threshold drops to 0.773 and 0.803. A likely reason is the vocabulary: the expansion terms of SPLADE come from web text and add few useful terms for malware text (\cref{sec:cases} shows examples).

\begin{figure}[!tbp]
\centering
\includegraphics[width=\columnwidth]{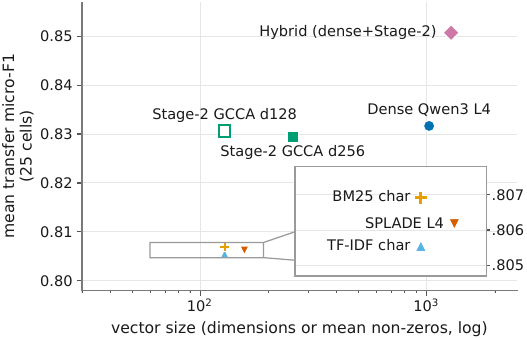}
\caption{Cost against quality on the test part: mean transfer micro-F1 against vector size (dimensions, or mean non-zero terms for SPLADE; seed 2 for the dense and hybrid systems). The fixed sparse systems reach most of the transfer quality with a small vector and no GPU.}
\label{fig:cost}
\end{figure}

\paragraph{Cost} \Cref{fig:cost} relates the transfer to the vector size. The fixed sparse systems reach 0.81--0.83 with 128 or 256 dimensions and need no GPU. The dense encoder needs 1,024 dimensions and a GPU, and the hybrid adds the two costs for a gain of 0.02. A deployment can thus choose the Stage-2 system for a CPU-only setting and the hybrid where the best transfer matters.

\paragraph{Answer to RQ1} All four encoder families give a usable shared space. The dense--sparse hybrid gives the best transfer, the Stage-2 GCCA pipeline is the best single system for static detection and retrieval at a fraction of the cost, and the \Lsdn{} objective is needed to keep both the family structure and the malware--benign axis. Network identifiers that occur in several views are the most valuable features.

\subsection{RQ2: Cross-view retrieval}\label{sec:rq2}

\begin{figure}[!tbp]
\centering
\includegraphics[width=\columnwidth]{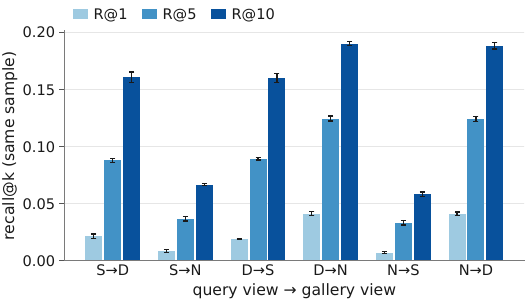}
\caption{Instance retrieval of the dense space on the test part: R@1, R@5 and R@10 of the other views of the same sample in a gallery of all 5,668 test samples, per direction (mean and standard deviation of three seeds).}
\label{fig:retrieval}
\end{figure}

Instance retrieval asks for the other views of the \emph{same} sample among all 5,668 test samples. It is the hardest task of the study (\cref{fig:retrieval}): the MRR over the six directions is 0.066--0.108, and the R@10 is 0.14--0.22. Family retrieval is much easier: pooled over the six directions, the first neighbour in another view belongs to the right family in 64--69\% of the queries. The directions differ: for the dense space, the family hit@1 is 0.93 for \xv{S}{D} and 0.92 for \xv{D}{S}, but 0.47--0.62 for the directions that involve the network view, where many pcaps hold only noise. The gap has a clear cause. Most families contain near-identical builds whose texts differ only in random tokens, so the correct sample competes with many family members that are equally good matches. In the Babuk case of \cref{sec:cases}, the right family is found at rank 1, but the exact sample is at rank 153.5 among near-duplicate Babuk rows. For an analyst, the family neighbour is the useful answer: it gives the label, the behaviour and the infrastructure of the family. Without training, cross-view retrieval fails: zero-shot Qwen3-Embedding and SPLADE reach an MRR of 0.003 and 0.009 and a family hit rate of 0.05 and 0.12.

\paragraph{Answer to RQ2} The space links the static and dynamic views of a sample at the family level (family hit@1 0.92--0.93) and the network view less well (0.47--0.62), while the exact sample is often hidden among near-identical builds (MRR up to 0.108). The training is essential: without it, cross-view retrieval is close to chance level.

\subsection{RQ3: Family structure and attribution}\label{sec:rq3}

\begin{figure}[!tbp]
\centering
\includegraphics[width=\columnwidth]{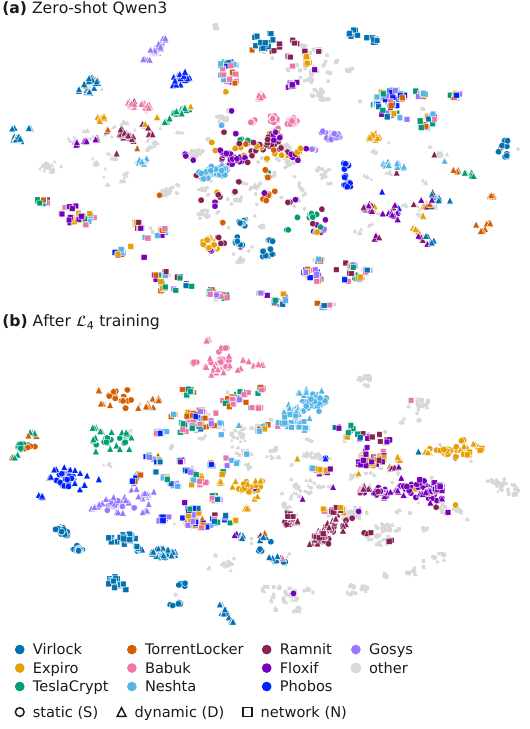}
\caption{t-SNE of the test vectors of 2,000 samples in three views (colour: the ten largest families; marker: view). (a) Zero-shot Qwen3-Embedding: each family forms one island per view. (b) After \Lsdn{} training (seed 2, centered views): the islands of a family move closer together.}
\label{fig:tsne}
\end{figure}

\begin{figure}[!tbp]
\centering
\includegraphics[width=\columnwidth]{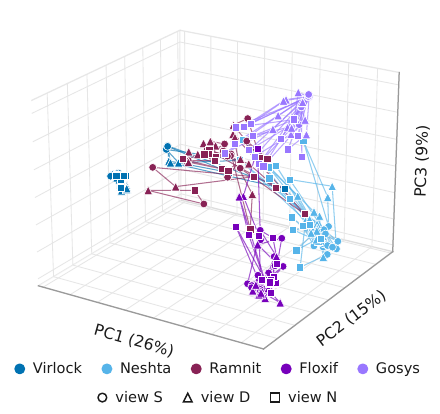}
\caption{Three-dimensional principal component analysis (PCA) of the trained dense space (test, centered views) for five families. Lines link the \vS, \vD{} and \vN{} vectors of one sample (15 samples per family).}
\label{fig:space3d}
\end{figure}

\begin{figure}[!tbp]
\centering
\includegraphics[width=\columnwidth]{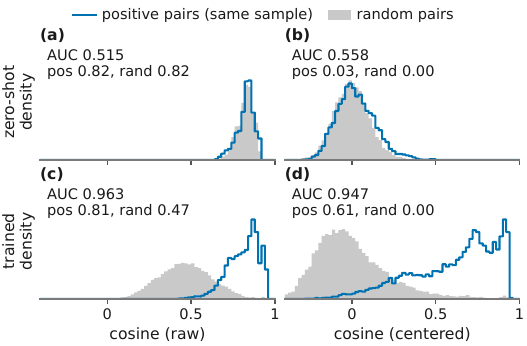}
\caption{Cosine similarity of the two views of one sample (positive pairs) and of random pairs (test). Rows: zero-shot and trained dense encoder; columns: raw and centered vectors. Training separates the positive pairs; centering moves the random pairs to zero.}
\label{fig:gap}
\end{figure}

\paragraph{The shared space} \Cref{fig:tsne} shows a t-distributed stochastic neighbour embedding (t-SNE)~\cite{vandermaaten2008visualizing} of 2,000 test samples in the three views, before and after training. Before training, each family forms separate islands, one for each view: 99.96\% of the ten nearest neighbours of a point are in the same view. The encoder reads three kinds of text and does not link them. After training (seed 2, centered views), the islands of one family move closer together: the share of same-view neighbours drops to 92\%, and the share of same-family neighbours rises from 68\% to 75\%. Most neighbours are still from the same view, so the map shows a family-level alignment, not a full mixing of the views. \Cref{fig:space3d} shows the effect for five families in three dimensions: the lines that link the three views of one sample stay inside the region of its family. \Cref{fig:gap} measures the alignment directly. Before training, the two views of one sample are no more similar than two random samples (AUC 0.515): all vectors lie in one narrow cone. After training, the views of one sample are clearly closer than random pairs (AUC 0.963). View centering moves the mean similarity of random pairs from 0.47 to 0.00 and keeps the separation (AUC 0.947).

\paragraph{Clusters and neighbours} The quantitative values agree with the maps (\cref{tab:retrieval}). A $k$-nearest-neighbour classifier on the fused \vSDN{} vectors labels 94--96\% of the test samples correctly for all trained systems, and the NMI of an unsupervised clustering is 0.80--0.83. The pairwise \vS--\vD{} model gives the tightest clusters (NMI 0.902), because it has no noisy network view to align. The zero-shot encoders are good \emph{within} a view (kNN 0.92 on static vectors) but have little family structure across views (NMI 0.45 and 0.56). Because kNN and NMI use the fused \vSDN{} vector, the per-direction family hit rates of RQ2 are the direct measure of the cross-view structure.

\begin{table}[!tbp]
\centering
\caption{Retrieval and family structure on the test part. MRR and family hit@1: six directions, gallery of all test samples. kNN: family accuracy of the nearest neighbours with the given query view. NMI and ARI: average-linkage clusters of the \vSDN{} vectors.}
\label{tab:retrieval}
\footnotesize
\setlength{\tabcolsep}{2.5pt}
\begin{tabular}{@{}l c c c c c c c@{}}
\toprule
System & MRR & \makecell{Fam.\\hit@1} & \makecell{kNN\\\vS} & \makecell{kNN\\\vSD} & \makecell{kNN\\\vSDN} & NMI & ARI \\
\midrule
Dense Qwen3 + LoRA & .066 & .663 & .956 & .959 & .953 & .824 & .675 \\
SPLADE & .072 & .673 & .951 & .953 & .948 & .820 & .661 \\
Stage-2 GCCA & \textbf{.108} & .663 & \textbf{.960} & .963 & \textbf{.960} & .832 & .651 \\
TF-IDF char & .074 & .642 & .936 & .950 & .943 & .795 & .555 \\
BM25 char & .073 & .640 & .934 & .951 & .943 & .814 & .611 \\
Pairwise \vS--\vD{} (dense) & .045 & \textbf{.693} & \textbf{.961} & \textbf{.965} & \textbf{.964} & \textbf{.902} & \textbf{.851} \\
Zero-shot Qwen3 & .003 & .050 & .923 & .946 & .944 & .450 & .119 \\
Zero-shot SPLADE & .009 & .119 & .918 & .951 & .949 & .559 & .158 \\
\bottomrule
\end{tabular}
\end{table}

\paragraph{Rare and unseen families} The rare-family rule separates the known families from the \emph{other} class (eight rare families, 8 test samples) with an AUROC of 0.983 on \vSDN{} vectors, 0.978 on \vSD{} and 0.966 on \vS{}, but only 0.665 on \vN{} (\cref{tab:openset}). The precision of \emph{other} is high in the cells with static input (0.82 for \xv{S}{S}, 0.84 for \xv{SD}{SD}) and very low across views (0.013 for \xv{S}{D}), so this rule is useful within a view. The true unseen-family test is the leave-families-out split. The leave-families-out model never saw six large families during training. On their 5,704 samples, the space flags them as unseen with an AUROC of 0.974 (\vSDN{} vectors), and its transfer on the known families (0.836 micro, one seed) matches the dense model on the main split (0.834). The space thus generalizes to families that it was not trained on, which is the basis of attribution and of cluster discovery for new families.

\begin{table}[!tbp]
\centering
\caption{Rare-family class (hybrid, test, mean of three seeds). The eight families with fewer than 10 training samples form the class \emph{other} (8 test samples); the threshold $\theta$ comes from validation data. Known: macro-F1 over the known families. Other P/R: precision and recall of \emph{other}.}
\label{tab:openset}
\footnotesize
\setlength{\tabcolsep}{2.5pt}
\begin{tabular}{@{}l c c c c c@{}}
\toprule
Cell & \makecell{Macro-F1\\(known)} & Micro-F1 & AUROC & \makecell{Other\\R} & \makecell{Other\\P} \\
\midrule
\xv{S}{S} & .935 & .967 & .966 & .583 & .818 \\
\xv{SD}{SD} & .928 & .972 & .978 & .542 & .841 \\
\xv{SDN}{SDN} & .920 & .967 & .983 & .417 & .571 \\
\xv{D}{D} & .892 & .943 & .894 & .083 & .082 \\
\xv{N}{N} & .472 & .510 & .665 & .042 & .048 \\
\xv{S}{D} & .864 & .913 & .866 & .292 & .013 \\
\xv{D}{S} & .879 & .929 & .912 & .333 & .010 \\
\bottomrule
\end{tabular}
\end{table}

\paragraph{Answer to RQ3} Families form clusters in the shared space (kNN accuracy 0.94--0.96 and NMI up to 0.83 on fused vectors; family hit@1 above 0.92 between the static and dynamic views), and the space flags families that it never saw in training (AUROC 0.974).

\subsection{RQ4: Cross-content detection and family transfer}\label{sec:rq4}

\begin{figure}[!tbp]
\centering
\includegraphics[width=\columnwidth]{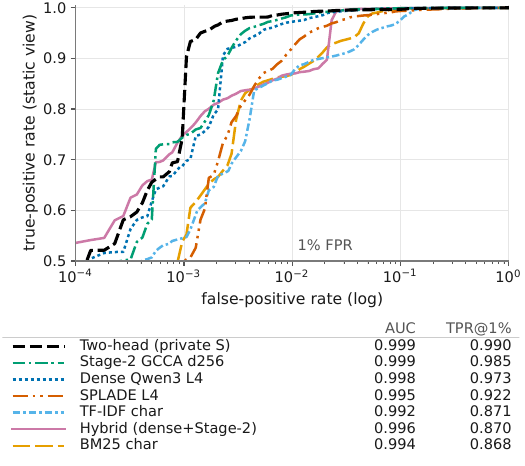}
\caption{ROC curves of static detection on the test part (log FPR axis; seed 2 for the dense and hybrid systems). The vertical line marks 1\% FPR. The two-head system keeps a TPR above 0.97 at this point. The legend gives the AUC and the TPR at 1\% FPR of each curve; seed 2 is the weakest hybrid seed at this point (TPR 0.870, against a three-seed mean of 0.946).}
\label{fig:roc}
\end{figure}

\paragraph{Detection} \Cref{tab:detection} and \cref{fig:roc} give the detection results. The detector is trained on static vectors only. On static test files, the hybrid reaches an AUC of 0.998. At the static threshold, it flags 99.6\% of the malware behaviour reports and 100\% of the malware pcaps (P1), although it never saw a benign report or pcap. In P2, the mixed set of malware reports (or pcaps) and benign binaries gives an AUC of 1.000, while the linear view-identity probe stays at 0.50, so a linear view cue does not explain the result.

The network result needs a careful reading. We split the malware pcaps by the coverage flag of \cref{sec:nnoise}. The recall is 1.000 on covered pcaps and 0.998--1.000 (three seeds) on noise-only pcaps, which hold no traffic of the sample. A pcap of a sandbox run thus lands on the malware side of the static threshold whatever it contains. The network recall shows that the space places malware runs on the malware side; it does not show that the detector would reject benign pcaps. The behaviour reports behave differently: the recall is 0.9995--1.000 for samples with covered pcaps and 0.991--0.996 for the others, so the report score changes with the activity of the run, which suggests that the detector reads the content of the report. Benign sandbox runs are needed to measure the false-positive rate on both views (\cref{sec:discussion}).

The two-head system adds the private static detector, which does not use the shared space, and raises the static F1 at the 1\% FPR threshold from 0.954 to 0.990 (95\% CI 0.989--0.991), with the same dynamic and network recall. Its TPR at 1\% FPR is 0.990.

\begin{table}[!tbp]
\centering
\caption{Malware detection on the test part. The threshold is set at 1\% FPR on the validation benign files. \vD/\vN{} recall: share of malware reports and pcaps above the static threshold (P1). Two-head F1 bracket: 95\% bootstrap CI; hybrid F1 bracket: range over three seeds. Hybrid and dense: mean of three seeds.}
\label{tab:detection}
\footnotesize
\setlength{\tabcolsep}{1.8pt}
\begin{tabular}{@{}l c c c c c@{}}
\toprule
System & AUC & F1 & \makecell{TPR@\\1\%FPR} & \makecell{\vD{}\\recall} & \makecell{\vN{}\\recall} \\
\midrule
\makecell[l]{Two-head\\(private \vS{} + hybrid)} & \textbf{.999} & \textbf{.990} {\scriptsize(.989--.991)} & \textbf{.990} & \textbf{.996} & \textbf{1.000} \\
\makecell[l]{Hybrid\\(shared space only)} & .998 & .954 {\scriptsize(.923--.976)} & .946 & \textbf{.996} & \textbf{1.000} \\
Dense Qwen3 + LoRA & .997 & .948 & .947 & \textbf{.996} & .999 \\
Stage-2 GCCA & \textbf{.999} & .974 & .985 & .978 & .962 \\
SPLADE & .995 & .893 & .922 & .773 & .803 \\
\midrule
\multicolumn{6}{@{}l}{\emph{Cross-set, static numeric detector without era fields}} \\
\multicolumn{6}{@{}l}{\emph{(train set $\to$ test set)}} \\
PE~ML $\to$ Win32 sets & .999 & .964 & .976 & -- & -- \\
Win32 $\to$ PE~ML & .965 & .857 & .697 & -- & -- \\
\bottomrule
\end{tabular}
\end{table}

The cross-set rows test a change of data source. A detector trained on the PE~ML sets transfers well to the Win32 sets (AUC 0.999), but a probe on header fields alone also reaches 0.990 in this direction, so the Win32 benign set differs from the malware in its headers. The reverse direction is the more informative test, and it is harder (AUC 0.965). The Win32 benign set is about a quarter of the size of the PE~ML benign set, so a detector trained on it sees less of the benign software that the PE~ML collection holds. Large benign collections from the same period as the malware are thus the better training source.

\begin{figure}[!tbp]
\centering
\includegraphics[width=\columnwidth]{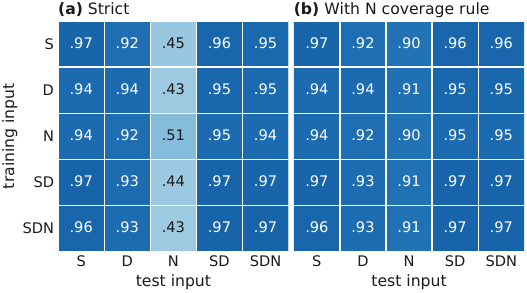}
\caption{Transfer matrix of the hybrid system on the test part (micro-F1, MLP head). Rows: the input of the training samples; columns: the input of the test samples. Left: strict protocol. Right: with the network coverage rule (abstain and fallback, \cref{alg:nabstain}).}
\label{fig:transfer}
\end{figure}

\begin{figure}[!tbp]
\centering
\includegraphics[width=\columnwidth]{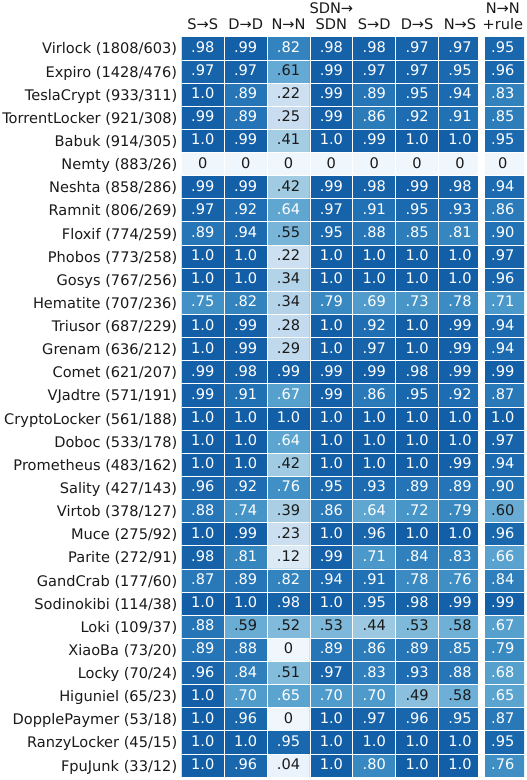}
\caption{Per-family F1 of the hybrid on the test part (mean of three seeds), for the 32 families with at least 10 training samples, sorted by size. Columns are cells of the transfer matrix; the last column applies the network coverage rule.}
\label{fig:familyf1}
\end{figure}

\paragraph{Family transfer} \Cref{fig:transfer} shows the transfer matrix of the hybrid. The diagonal cells are high (\xv{S}{S} 0.967, \xv{D}{D} 0.943, \xv{SDN}{SDN} 0.970). The off-diagonal cells show the main result of the paper: a classifier trained on binaries labels behaviour reports with a micro-F1 of 0.920, a classifier trained on reports labels binaries with 0.942, and a classifier trained on pcaps labels binaries with 0.937. The training makes this transfer possible: with the same dense encoder, \xv{S}{D} is 0.894 after training and 0.035 without it. Fused inputs help on average (\xv{SD}{S} reaches 0.972), but not for every family (\cref{fig:familyf1}). The \xv{N}{S} cell (0.937) is much higher than \xv{S}{N} (0.447): the network vectors of the training samples were pulled into their family regions during training, so a classifier fitted on them learns regions that test binaries also fall into, while test pcaps that hold only noise cannot be placed. The network column (the cells with pcaps as test input) is low under the strict protocol (without the coverage rule) (0.43--0.51), because 65\% of the test pcaps hold only sandbox background traffic; RQ5 analyses this column and the coverage rule that raises it to 0.90--0.91.

\paragraph{Per family} \Cref{fig:familyf1} breaks the cells down by family. Of the 23 families with at least 200 training samples, 14 reach an F1 of 0.9 or more in the five cells \xv{S}{S}, \xv{D}{D}, \xv{SDN}{SDN}, \xv{S}{D} and \xv{D}{S}. The other families show three patterns. Families with the same run-time behaviour are confused in the dynamic view: TeslaCrypt and TorrentLocker reach 0.89 in \xv{D}{D}, but 0.99 in \xv{SDN}{SDN}, because the static view separates them (\cref{sec:cases}). Some file infectors, such as Hematite, Virtob and Parite, are harder in the dynamic view, where infection traces look alike. Nemty fails in every cell, because its test samples are a different build from its training samples (\cref{sec:cases}). The network column shows the effect of noise-only pcaps: \xv{N}{N} alone falls below 0.3 for several families, while the coverage rule brings most families to 0.83 or more.

\paragraph{Answer to RQ4} A detector trained on static vectors with static-only benign files flags 99.6\% of malware reports at the static threshold, with content-based evidence; the pcap recall of 1.000 also holds for noise-only pcaps and needs benign runs to be interpreted. The two-head system reaches an F1 of 0.990 on binaries. Family classifiers transfer across views with micro-F1 values of 0.92--0.94 between the static and dynamic views.

\subsection{RQ5: Robustness}\label{sec:rq5}

\begin{figure*}[!tbp]
\centering
\includegraphics[width=\textwidth]{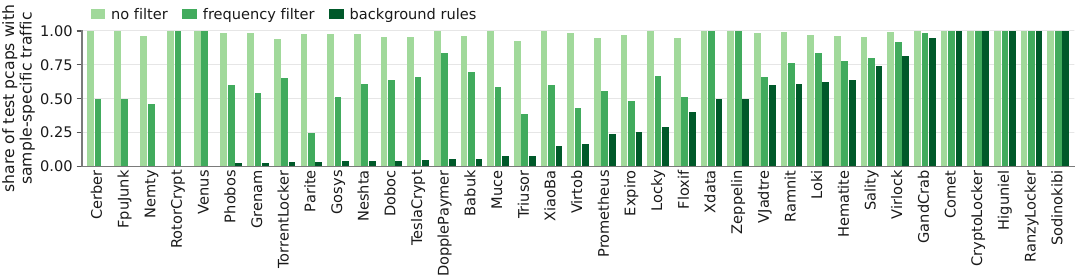}
\caption{Share of pcaps with sample-specific traffic per family (test part): without a filter, with the frequency filter, and with the background rules. For many families, almost no pcap keeps traffic of the sample itself (for example Phobos: 2.3\%).}
\label{fig:ncoverage}
\end{figure*}

\paragraph{Noise-only pcaps and missing views} The network view is the weakest view, and the reason is the data, not the encoder. After the background rules, only 34.9\% of the test pcaps keep a sample-specific item; the others show only the traffic of the sandbox guest. \Cref{fig:ncoverage} shows that the coverage varies strongly by family: some families contact their servers in almost every run, while others (for example Cerber, Nemty and Venus) almost never do. On covered pcaps, the \xv{N}{N} cell reaches 0.882; on noise-only pcaps it falls to 0.311 (\cref{tab:nabstain}). The coverage rule abstains on the 65\% of noise-only pcaps. When only the pcap is available, the system labels the covered 34.9\% with a micro-F1 of 0.882 and reports the rest as \emph{no network evidence}. When the report is also available, the rule falls back to the dynamic view for noise-only pcaps; with this fallback, the network column reaches 0.902 for \xv{N}{N} and 0.900 for \xv{S}{N}, against 0.510 and 0.447 under the strict protocol. The fused vector is robust on its own: \vSDN{} on noise-only samples reaches 0.981, so a missing or empty network view does not hurt the fused input.

\begin{table}[!tbp]
\centering
\caption{Network coverage rule (hybrid, test, micro-F1). Covered: pcaps with sample-specific traffic after the background rules (34.9\% of the test pcaps). Fallback: noise-only pcaps take the prediction of the \vD{} (or \vSD) input.}
\label{tab:nabstain}
\footnotesize
\setlength{\tabcolsep}{2.5pt}
\begin{tabular}{@{}l c c c c@{}}
\toprule
Cell & Strict & \makecell{Covered\\rows} & \makecell{Noise-only\\rows} & \makecell{With\\fallback} \\
\midrule
\xv{N}{N} & .510 & .882 & .311 & \textbf{.902} \\
\xv{S}{N} & .447 & .870 & .220 & \textbf{.900} \\
\xv{D}{N} & .433 & .863 & .202 & \textbf{.914} \\
\xv{SDN}{N} & .433 & .871 & .198 & \textbf{.910} \\
\xv{SDN}{SDN} & .970 & .948 & .981 & .970 \\
\bottomrule
\end{tabular}
\end{table}

\begin{figure*}[!tbp]
\centering
\includegraphics[width=\textwidth]{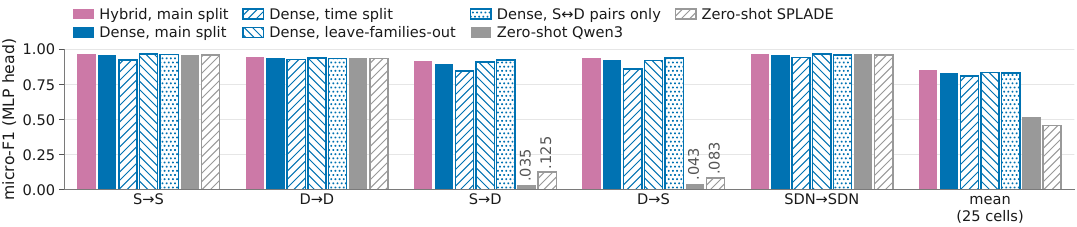}
\caption{Robustness scenarios on the test part (micro-F1, MLP head). Main: the hybrid and the dense model with the main split (mean of three seeds). The scenario models use the dense encoder (one seed) and compare with the dense main bar. Time split: training on the oldest 60\% of the samples. Leave-families-out: six families unseen in training (known families shown). \vS--\vD{} pairs only: no network view in training. Zero-shot: pre-trained encoders without our training.}
\label{fig:scenarios}
\end{figure*}

\paragraph{Time, unseen families and the third view} \Cref{fig:scenarios} compares the main hybrid with three scenario models (time split, leave-families-out, and \vS--\vD{} pairs only) and the zero-shot references. The scenario models use the dense encoder, so we compare them with the dense model on the main split (mean transfer 0.834, \xv{S}{D} 0.894). The time split costs 0.024 in mean transfer (0.810) and 0.048 on \xv{S}{D} (0.846); the within-view cells stay above 0.92. The leave-families-out model (one seed) keeps the transfer of the known families (0.836); its test part has no held-out family, so it also has no Nemty samples, which fail in the main test. The pairwise \vS--\vD{} model has the same mean transfer as the three-view model (0.833) and is better on the static--dynamic cells (\xv{S}{D} 0.923 against 0.894): a network view that is often empty takes some capacity from the other pairs. The three-view model pays this small cost for one gain that the pairwise model cannot give: it reads pcaps. The zero-shot encoders confirm that the cross-view cells come from the training: they keep the within-view cells (\xv{S}{S} 0.96) but fail across views (\xv{S}{D} 0.035 and 0.125).

\begin{table}[!tbp]
\centering
\caption{Packed and not packed test samples (hybrid, micro-F1; recall at the static threshold).}
\label{tab:packed}
\footnotesize
\setlength{\tabcolsep}{2.5pt}
\begin{tabular}{@{}l c c c c c c c@{}}
\toprule
Group & Share & \xv{S}{S} & \xv{D}{D} & \makecell{\xv{SDN}{}\\\textsf{SDN}} & \xv{S}{D} & \makecell{\vS{}\\recall} & \makecell{\vD{}\\recall} \\
\midrule
Packed & .473 & .978 & .930 & .973 & .924 & .999 & 1.000 \\
Not packed & .527 & .961 & .945 & .971 & .916 & .987 & .995 \\
\bottomrule
\end{tabular}
\end{table}

\paragraph{Packed samples} Packing hides the code and most strings of a binary, and it is a classic problem of static analysis~\cite{aghakhani2020malware}. In our test part, 47.3\% of the samples carry a packer mark or a high-entropy section. \Cref{tab:packed} shows no loss of family accuracy or malware recall on them. The static family cell is even higher on packed samples (0.978 against 0.961), and the static detection recall is 0.999. A likely reason is that the samples of a family are often packed in the same way, so the packer marks and the section layout become part of the family fingerprint (as in the UPX-packed Expiro samples of our test part). The dynamic and network views, which packing does not hide, are aligned with this fingerprint. The false-positive rate on packed benign files is a separate question that we leave to future work (\cref{sec:discussion}).

\paragraph{Answer to RQ5} The space is robust to packing and to unseen families, loses 0.024 of mean transfer under a time split, and handles noise-only network views with the coverage rule (micro-F1 0.882 on covered pcaps; 0.902 with the dynamic fallback) or with the fused vectors.

\section{Discussion and future directions}\label{sec:discussion}

\paragraph{What the shared space changes} The results show that the views of Windows malware can share one space, and that this space carries both the family and the malware--benign axis across views. Three practical uses follow. \emph{Label reuse}: the labels of one view train classifiers for all views, so a team with labelled binaries can classify reports and covered pcaps (\xv{S}{D} 0.920; \xv{S}{N} 0.870 on covered pcaps). \emph{Detection without benign behaviour data}: a threshold set with static-only benign files flags 99.6\% of malware reports. \emph{Evidence linking}: nearest neighbours across views connect a pcap to binaries and reports of the same family, and the terms of a lexical model explain the link.

\paragraph{Choice of encoder} No single encoder family wins every task, and the hybrid design follows from this. The dense encoder brings context, the fixed sparse Stage-2 pipeline brings the best static detection and instance retrieval among the shared spaces, a lexical BM25 model brings readable explanations, and the concatenation of the dense and Stage-2 vectors gives the best transfer of all systems. For a CPU-only deployment, the Stage-2 system alone keeps 97\% of the hybrid transfer (0.829 against 0.851). The weak result of the learned sparse encoder suggests that its pre-trained vocabulary does not fit malware text; a vocabulary built from malware reports is a direct next step.

\paragraph{Future directions} Several directions extend the system. \emph{Benign behaviour and traffic}: the data hold no benign reports or pcaps, so the false-positive rate on these views, and on packed benign files, is open; sandbox runs of a benign sample set would measure it, together with a non-linear view-identity probe. The same runs would show how a detector separates benign pcaps from malware pcaps that hold only sandbox noise, which all land on the malware side today. \emph{More sandboxes}: all reports and pcaps come from one sandbox with one 32-bit Windows~7 guest; a second sandbox would test the transfer across report formats. \emph{Longer and richer network evidence}: 65\% of the sandbox pcaps hold no sample-specific traffic; longer runs, simulated services and network evidence from production sensors would raise the coverage, and the coverage rule already tells the system when to trust the view. \emph{Instance-level retrieval}: the space is tuned for families; hard negatives from the same family and finer serialization of build-specific details would raise the instance rank for forensic linking of one sample. \emph{Family granularity}: labels such as Nemty cover several builds; a hierarchical label (family and build) or cluster discovery inside a family would match the structure that the space already shows. \emph{Adaptive adversaries}: an attacker who knows the encoder may add decoy strings or traffic; the view-consistency of the space offers a defence, because a decoy in one view must be matched in the other views, and we plan to study this with adversarial training~\cite{pierazzi2020intriguing}. \emph{Drift}: the time split costs 0.024 in mean transfer; periodic adapter updates and drift detection on the shared vectors~\cite{jordaney2017transcend} would keep the space current. \emph{More views and platforms}: the same design applies to memory dumps, disassembly and other platforms, where earlier work on Android detection and cross-platform ransomware fingerprinting provides data and features~\cite{karbab2021petadroid,karbab2023swiftr}.

\section{Conclusion}\label{sec:conclusion}

This paper showed that the static, dynamic and network views of Windows malware can share one embedding space, and that this space lets a model trained on one view work on any view. The method serializes each view as text, trains one encoder with a pair loss, a cross-view supervised contrastive loss and a benign prototype margin, and centers each view to remove the modality gap. A comparison of four encoder families found that a hybrid of a dense encoder and a GCCA-aligned sparse pipeline gives the best transfer, and that the fixed sparse pipeline is a strong and cheap peer. A coverage rule handles pcaps with only sandbox noise, and a private static detector completes a two-head system.

On 29,654 three-view samples of 40 families and 223,793 static-only files, a detector trained on static vectors flags 99.6\% of malware behaviour reports, a classifier trained on binaries labels behaviour reports with a micro-F1 of 0.920, and the two-head system reaches an F1 of 0.990 at a 1\% false-positive threshold. The space flags unseen families with an AUROC of 0.974 and stays useful for packed samples and under a time split. These results make cross-view analysis a practical tool: an analyst can start from whatever evidence is at hand, a binary, a report or a pcap, and reach the family, the related samples and the terms that link them. The code, the data set with its full hash lists and the models are public, so that later work can use the same samples, splits and protocols.

\section*{Declaration of competing interest}
The author declares no known competing financial interests or personal relationships that could have appeared to influence the work reported in this paper.

\section*{Data availability}
The code, the data and the models of this study are openly available (\cref{sec:repro}):
\begin{itemize}
\item Code and reproduction guide: \url{https://github.com/Mouatez/windows-malware-incomplete-evidence}
\item Dataset (hash lists with family, label and split of every sample, split files, parsed views and run outputs): \url{https://huggingface.co/datasets/Mouatez/windows-malware-incomplete-evidence}
\item Mirror of the data on Kaggle: \url{https://www.kaggle.com/datasets/mouatez/windows-malware-incomplete-evidence}
\item Models: \url{https://huggingface.co/Mouatez/windows-malware-incomplete-evidence-models}
\end{itemize}
The malware binaries are not distributed: their SHA-256 hashes allow a download from public malware repositories, and the PE~ML files are available from their source~\cite{lester2021pe}.

\bibliographystyle{IEEEtran_doi}  
\bibliography{refs}

\iffullpaper  
\clearpage
\section*{Supplemental Material}
\setcounter{section}{0}\setcounter{figure}{0}\setcounter{table}{0}\setcounter{algorithm}{0}
\renewcommand{\thesection}{S\arabic{section}}
\renewcommand{\thefigure}{S\arabic{figure}}
\renewcommand{\thetable}{S\arabic{table}}
\renewcommand{\thealgorithm}{S\arabic{algorithm}}
\renewcommand{\theHsection}{S\arabic{section}}
\renewcommand{\theHfigure}{S\arabic{figure}}
\renewcommand{\theHtable}{S\arabic{table}}
\renewcommand{\theHalgorithm}{S\arabic{algorithm}}

\noindent \iffullpaper This part\else This document\fi{} holds two parts of the paper that are not in the main text because of the page limit: the reproducibility details (\cref{sec:repro}) and the case studies (\cref{sec:cases}). Numbers with the prefix S refer to \iffullpaper this part\else this document\fi. Numbers without the prefix refer to the paper.

\begingroup\let\subsection\section  
\subsection{Reproducibility and open data}\label{sec:repro}

We release the code, the data and the models of this study; the Data availability statement gives the links. The release has no executable files.
\begin{itemize}
\item \textbf{Code}: feature extraction, serialization, training and evaluation, the driver of every run, the configuration of every table, and a Nix flake that pins all tools.
\item \textbf{Data}: for each of the 29,654 three-view samples and the 24,120 Win32 benign files, the MD5, SHA-1 and SHA-256 hashes, the size, the import hash, the family, the label, the sandbox analysis time, the packed flag and the split part under each protocol; the 199,673 PE~ML ids with label and split; all split files; and the parsed static, dynamic and network views of every sample.
\item \textbf{Models}: the LoRA adapters of the seven dense runs and the SPLADE checkpoint.
\item \textbf{Run outputs}: the scores, test embeddings, metrics, configurations and logs of the 114 runs that the tables cite, with a sha256 manifest.
\end{itemize}
The reproduction guide has three levels. Level~1 rebuilds every table from the released scores on a CPU in a few minutes: it checks the sha256 of each file, computes the metrics again from the raw scores and compares the tables with the published ones. Level~2 embeds the test samples again with the released weights on one GPU in about 20 minutes; in our check on a clean copy of the release, every new vector matched its released vector (smallest cosine 1.000). Level~3 trains every model again from the parsed views.

\endgroup
\FloatBarrier

\section{Applications and case studies}\label{sec:cases}

\begin{table*}[!tbp]
\centering
\caption{Case studies on test samples. Ranks are in the dense space (gallery of 5,668 test samples); predictions come from the hybrid heads.}
\label{tab:cases}
\small
\begin{tabularx}{\textwidth}{@{}l l >{\raggedright\arraybackslash}X >{\raggedright\arraybackslash}X@{}}
\toprule
Case & Views available & What the space gives & What explains it \\
\midrule
GandCrab & \vS, \vD, \vN{} (covered) & same sample at rank 1 in all \vS{} and \vD{} directions; family in every cell & domain \texttt{yahoo} in the strings, the DNS events and the DNS queries \\
Babuk & \vS, \vD, \vN{} (noise-only) & family at rank 1; the exact sample at rank 153.5 among near-duplicates & path \texttt{c:\textbackslash stop-adw.txt} as a string and as a file access \\
TorrentLocker & \vS, \vD{} & \vD{} alone gives TeslaCrypt; \vSD{} and \vSDN{} give TorrentLocker & both families write the same ransom-note file; strings differ \\
Phobos & \vN{} (noise-only), \vD & \xv{N}{N} wrong; fallback to \vD{} right & pcap holds only guest update traffic \\
Nemty & \vS, \vD, \vN & wrong family in every cell; low similarity to all training samples & test build differs from the training build \\
\bottomrule
\end{tabularx}
\end{table*}

The shared space supports analyst workflows that single-view models cannot support. We show five of them on test samples (\cref{tab:cases}). All values come from the stored test outputs; no sample was executed.

\begin{figure*}[!tbp]
\centering
\includegraphics[width=\textwidth]{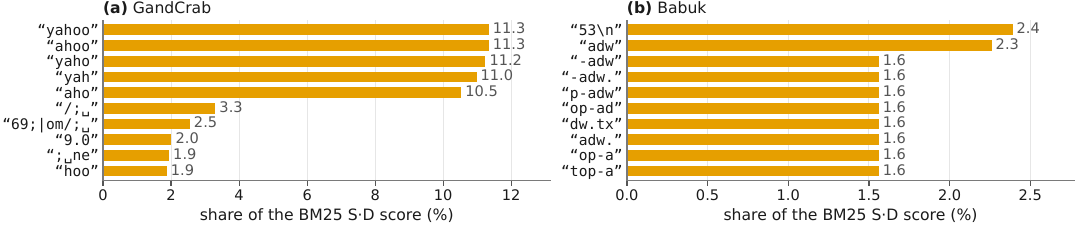}
\caption{Shared terms that explain a static--dynamic match (BM25 character grams; share of the match score). (a) GandCrab: the grams of the domain \texttt{yahoo}. (b) Babuk: a flat score; most top grams come from the path \texttt{c:\textbackslash stop-adw.txt}, a string of the binary and a file that the sample searches for at run time.}
\label{fig:caseterms}
\end{figure*}

\paragraph{From a pcap or a report to the family and the binary} A GandCrab sample shows the system when all views carry evidence. A static query finds the behaviour report and the pcap of the \emph{same} sample at rank 1, and every head of the hybrid predicts GandCrab. The match can be explained with a lexical model of the same texts. The BM25 character model, one of the fixed sparse peers, attributes 55\% of its static--dynamic score to the grams of one name (\cref{fig:caseterms}a). The domain \texttt{yahoo.com} is a string of the binary, the report holds the DNS answer \texttt{mta7.am0.yahoodns.net}, and the pcap queries \texttt{yahoo.com} 15 times (\cref{fig:sample}). An analyst who holds only the pcap gets the family, similar binaries for a static signature, and the term that links them.

\paragraph{Explaining a family match} A Babuk sample shows the typical case of a large family. The space returns Babuk at rank 1 in the static and dynamic directions, but the exact sample only at rank 153.5, because the 305 Babuk test samples are near-duplicates. Here the BM25 score spreads over many terms, but nine of the ten top grams come from one path, \texttt{c:\textbackslash stop-adw.txt} (\cref{fig:caseterms}b). The path is a string of the binary, and the report shows 32 searches for this file. The static string and the dynamic file access are the same artefact, which an analyst can turn into a detection rule. The learned sparse encoder gives no such clarity: its top shared terms are expansion terms without a visible link to the text (for example \texttt{expo} and \texttt{arab}). For explanation, a lexical model such as BM25 is the better tool; the system runs it next to the shared space to explain a match.

\paragraph{Fusion resolves ambiguous behaviour} The behaviour report of a TorrentLocker sample is almost the same as the reports of TeslaCrypt training samples: both create and delete the same ransom-note file and check the same archive name. The dynamic view alone therefore gives TeslaCrypt. The static view separates the two families (strings and a build path), and the fused \vSD{} and \vSDN{} vectors keep this evidence and give TorrentLocker. The shared space allows this fusion at inference time without a model for each view combination.

\paragraph{Abstaining on an empty pcap} The pcap of a Phobos sample holds only the update traffic of the guest system: one address range of the browser vendor and the user agent of the update service. The background rules remove both, and the coverage flag is zero. The network head would answer Neshta; the fallback to the dynamic view answers Phobos with a probability of 1.000. Only 2.3\% of the Phobos test pcaps are covered, so this rule is essential for such families.

\paragraph{Flagging a new build} Nemty has 883 training samples, but its 26 test samples are a different build: another header time stamp, another packer setting, a different ransom-note behaviour, and no traffic of its own. The split puts the two builds in different parts by design. Every head predicts another ransomware family, and the median cosine from a Nemty test sample to its nearest Nemty training sample is only 0.49 in the static view, against 1.00 between training samples. The test build also shares the ransom-note trace of TorrentLocker and TeslaCrypt, so a label error in the source data is another possible explanation. Either way, the low similarity to all training samples of the label is a useful signal for an analyst, and a distance-based novelty score on the shared space is a direct extension of the rare-family rule.

\fi

\end{document}